\documentclass[conference]{IEEEtran}
\IEEEoverridecommandlockouts
\usepackage{cite}
\usepackage{amsmath,amssymb,amsfonts}
\usepackage{algorithmic}
\usepackage{graphicx}
\usepackage{textcomp}
\usepackage{xcolor}
\usepackage[normalem]{ulem}
\usepackage{booktabs}
\usepackage{array}
\usepackage{multirow}
\usepackage{arydshln}
\usepackage{verbatim}

\def\BibTeX{{\rm B\kern-.05em{\sc i\kern-.025em b}\kern-.08em
T\kern-.1667em\lower.7ex\hbox{E}\kern-.125emX}}
\newcommand{\task}[1]{\textsc{#1}}

\begin{document}

\title{AGEN-Compiler: An Agent-Assisted Meta-Compiler for Neural Network Accelerators}
\author{
\IEEEauthorblockN{Zhouhua Xie\textsuperscript{1,*}, Jeffrey Yu\textsuperscript{1,*}, Steve Dai\textsuperscript{2}, Ben Keller\textsuperscript{2}, and Priyanka Raina\textsuperscript{1}}
\IEEEauthorblockA{%
\begin{tabular}[t]{@{}c@{\hspace{0.5in}}c@{}}
\textsuperscript{1}Department of Electrical Engineering & \textsuperscript{2}NVIDIA Research \\
Stanford University & NVIDIA Corporation \\
Stanford, CA, USA & Santa Clara, CA, USA \\
\texttt{\{xzh015, jeffreyy, praina\}@stanford.edu} & \texttt{\{sdai, benk\}@nvidia.com}
\end{tabular}}
\thanks{\textsuperscript{*}These authors contributed equally.}
}

\maketitle
\thispagestyle{plain}
\pagestyle{plain}

\begin{abstract}
Custom accelerators deliver the performance that neural network inference demands, but each needs a compiler that maps workloads onto it efficiently, and building one by hand takes substantial expert effort. LLM agents can write efficient kernels for accelerators, but they repeat their search and validation whenever the workload shape, quantization scheme, or hardware changes.
We present AGEN-Compiler, a meta-compiler with which agents build an optimizing compiler for a new accelerator: agents write its hardware-specific components and performance models, and a shared analytical core then derives mappings for subsequent workloads, so agent effort is spent once per accelerator and not once per kernel.
On Gemmini, compilers generated in one autonomous run execute ResNet-18 1.40$\times$ faster than directly agent-written code.
On Trainium2, an expert-guided compiler built for 14 kernels compiles all 28 new shapes without tuning and runs Llama-3.1-8B and Qwen3-8B at 0.90--1.13$\times$ vendor-library speed.
Accelerators that agents co-design with AGEN-Compiler are \mbox{1.4--1.9$\times$} faster on average than those with agent-written mapping under the same area budget.

\end{abstract}


\section{Introduction}\label{sec:intro}

Neural network inference increasingly runs on custom accelerators, from low-power edge chips to datacenter processors, because they deliver performance that general-purpose hardware cannot~\cite{alphavision,trainium}. Reaching that performance depends on a compiler that selects tiling, tensor placement, and data transfer scheduling for each workload, and building one is a barrier to adopting a new accelerator~\cite{autocomp}. One difficulty is the size of the space to optimize, which spans combinations of operator subgraphs, operand shapes, fusion choices, quantization schemes, and hardware backends. Operators and shapes alone are numerous: in BackendBench, which records the PyTorch operators of 155 models with their input arguments, we count 18,208 distinct combinations~\cite{backendbenchtraces}. Changes to models and accelerator designs continually add further combinations.

\begin{figure*}[t]
\centering
\includegraphics[width=\textwidth]{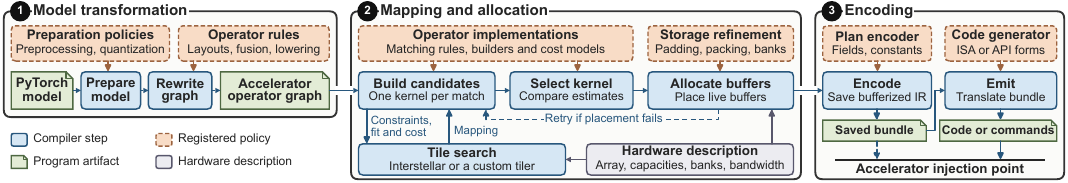}
\caption{AGEN-Compiler flow for an accelerator. Registered policies guide model transformation and encoding. The shared analytical core selects tile sizes and kernels using the hardware description and registered performance models, then allocates buffers under the accelerator's storage constraints.}
\label{fig:architecture}
\end{figure*}

LLM agents offer a practical way to optimize individual points in this space.
Systems such as Autocomp~\cite{autocomp} and AccelOpt~\cite{accelopt} generate efficient kernels by iteratively modifying code and evaluating correctness and performance.
This effort can be worthwhile for frequently executed or performance-critical kernels, but repeating it across the full space is expensive.
Moreover, the resulting code often specializes decisions that must change with the workload or hardware: 11 of the 14 released AccelOpt kernels we inspected hardcode shape-dependent dimensions~\cite{accelopt}.
Supporting the long tail of kernel variants therefore calls for a compiler that derives efficient implementations from reusable optimization machinery, while allowing additional tuning where its benefits justify the cost.

Existing approaches reduce the effort of building such a compiler only in part.
Hardware generators such as Gemmini and Voyager amortize it by providing compiler support across configurations of their architecture templates~\cite{gemmini,voyager}, but extending beyond those templates requires new compiler support.
ACT and Zomboss make accelerator-specific code generation reusable and differ in how mappings are chosen. ACT derives a backend's instruction selection and memory allocation from the accelerator's ISA description, and that backend compiles kernels that an upstream compiler has already fused and tiled~\cite{act}. Zomboss builds on such a generated backend and exposes the mapping decisions, including tiling, fusion, and scheduling, to a search agent through a constrained interface~\cite{zomboss}: machine semantics are reused across workloads, but each workload's mapping is found by a new search.
In both, mapping stays outside the reusable part. This leaves an opportunity to direct agents at the compiler instead of at each kernel: agents write the hardware-specific parts of an optimizing compiler for a new accelerator, and that compiler then derives the mapping of each supported workload.

Our approach rests on the observation that many optimizations found by agents lie in a structured space that a compiler can search systematically.
Six of Autocomp's nine optimization steps for a representative GEMM involve double buffering, overlapping loads with computation, increasing data reuse, or loading larger tiles~\cite{autocomp}.
Analytical performance models can guide tile sizes, loop order, and tensor residency~\cite{interstellar,timeloop}, while explicit resource and dependency constraints govern buffering, placement, and memory banking~\cite{dory,unifiedbuffer,cosma,deeploy}.
Operator-specific algorithms can also be encoded once and reused.
For example, the fused matrix multiplication and softmax pattern recovered by AccelOpt~\cite{accelopt}, as in FlashAttention~\cite{flashattention}, can become a compiler implementation whose tile sizes are selected separately for each workload.

We present \textbf{AGEN-Compiler}, an agent-assisted meta-compiler that turns this reusable structure into a means of generating optimizing compilers for single-core neural network accelerators.
Building on Voyager~\cite{voyager}, AGEN-Compiler retains a shared analytical mapping and memory-allocation core while agents implement hardware-specific compiler components and performance models through explicit extension points (Fig.~\ref{fig:architecture}).
Once these components are available, the compiler derives mappings for supported workloads as operand shapes and hardware resources change.
New operators, quantization schemes, or hardware capabilities may require further agent work, but that work extends reusable compiler support and benefits subsequent compilations.

To make this development process systematic, hierarchical guides connect each agent task to the relevant compiler interfaces, reusable components, and validation procedures.
The resulting compiler also supports hardware-software co-design: as an agent changes the accelerator, shared optimization derives new mappings, helping distinguish architectural improvements from differences in mapping quality.

Our contributions are as follows:
\begin{itemize}
\item We present \textbf{AGEN-Compiler}, a meta-compiler that combines shared analytical mapping and memory allocation with agent-generated compiler components, using hierarchical guidance and validation feedback to support compiler development for new accelerators.
\item We demonstrate performance and reuse on Gemmini. Compilers generated in a single autonomous agent run execute ResNet-18 on average $1.40\times$ faster than directly agent-written code, and a follow-up run extends such a compiler to MobileNetV2. Without further changes, the resulting compiler also compiles 2,065 distinct operator shapes from the BackendBench traces, of which 1,775 execute correctly.
\item We demonstrate reuse on a commercial accelerator and during hardware-software co-design. On Trainium2, our expert-guided implementation outperforms the released AccelOpt kernels on 12 of 14, compiles all 28 new input shapes without tuning, and runs two LLMs at $0.90$--$1.13\times$ the speed of the vendor's inference library. In co-design under the same area budget, accelerators that agents develop with AGEN-Compiler and its guides are faster than those with agent-written mapping, by a geometric mean of $1.4\times$ and $1.9\times$ at budgets of 0.8 and 1.6~mm$^2$.
\end{itemize}

\section{Related Work}\label{sec:prior}

\textbf{Compiler construction.}
TVM, XLA, and MLIR~\cite{tvm,xla,mlir} provide reusable optimization and lowering infrastructure, but new accelerators still require hardware-specific support.
Scheduling languages and kernel DSLs~\cite{exo,halide,triton,exo2} expose reusable schedules, while developers supply hardware interfaces and optimization strategies.
VEGA~\cite{vega} uses a transformer trained on existing backends to generate the backend functions of a new processor from its target description files.

\textbf{Analytical mapping and semantics.}
Analytical methods automate mapping decisions: Timeloop~\cite{timeloop}, Interstellar~\cite{interstellar}, and MAESTRO~\cite{maestro} analyze mappings; DORY~\cite{dory}, COSMA~\cite{cosma}, Deeploy~\cite{deeploy}, Unified Buffer~\cite{unifiedbuffer}, and Twill~\cite{twill} automate scheduling or storage under resource constraints.
Connecting mappings to hardware requires instruction semantics.
UNIT~\cite{unit} and AMOS~\cite{amos} automate instruction matching, 3LA~\cite{3la} and TAIDL~\cite{taidl} support specification-based validation, and TensorLift~\cite{tensorlift} extracts semantics from RTL.
ACT~\cite{act} generates executable backends from tensor ISA specifications, but leaves operator fusion and tiling to XLA.
These mechanisms are reusable, but developers must still write a hardware description, operator implementations, and a performance model for each new accelerator.

\textbf{Agent-based optimization.}
Agents supply implementation effort, but reuse depends on the generated artifact.
Autocomp~\cite{autocomp}, AccelOpt~\cite{accelopt}, cuPilot~\cite{cupilot}, KernelEvolve~\cite{kernelevolve}, and AI as a Compiler~\cite{aicompiler} generate, optimize, or lower workload implementations, while AgentCompile~\cite{agentcompile} and Li et al.~\cite{agentskillsnpu} extend agent assistance to complete-model deployment.
Strategies and some kernels generalize, but this differs from generating a compiler that derives subsequent mappings.
To increase reuse, Zomboss~\cite{zomboss} shares compiler support while retaining agent-driven mapping search.
Moving agent effort into reusable tools, Magellan~\cite{magellan} evolves compiler heuristics, but focuses on optimization algorithms rather than constructing accelerator-specific compiler support.

Together, these advances leave an integration problem: constructing hardware-specific compiler support that preserves systematic mapping across workloads and design points.

\section{The AGEN-Compiler Architecture}\label{sec:arch}

AGEN-Compiler uses agents to develop reusable hardware-specific components, while a shared analytical core searches mappings and allocates memory for supported workloads without per-kernel agent optimization.
Given an accelerator and its \emph{injection point}, the interface in its software or hardware stack that accepts the compiler's output, an agent instantiates AGEN-Compiler through \task{target registration}: it describes the accelerator's resources and implements the hardware-specific compiler components and performance models at the extension points of Table~\ref{tab:extensions}. Appendix~\ref{app:interface} details this interface, with an example instantiation.
When a workload brings operators, a quantization scheme, or an input layout that the registration does not yet cover, \task{workload binding} resolves the gap.
The agent chooses input preprocessing and quantization and checks the transformed workload against the original PyTorch workload's outputs on representative inputs, the numerical reference.

\begin{table}[t]
\caption{Hardware-specific extension points per compiler stage, for Voyager (V), ALPhA-Vision (A), Gemmini (G), and Trainium2 (T).}
\label{tab:extensions}
\centering
\footnotesize
\setlength{\tabcolsep}{3pt}
\begin{tabular}{@{}>{\raggedright\arraybackslash}p{0.72in}>{\raggedright\arraybackslash}p{2.62in}@{}}
\toprule
\textbf{Stage} & \textbf{Hardware-specific extension points (accelerators)} \\ \midrule
\textbf{Model transformation} & Input preprocessing (G); quantization (A, G); operator semantics (all); legalization (A, T); normalization policy (V, G, T); operator lowering (G, T) \\ \addlinespace[1.5pt] \hdashline[2pt/2pt] \addlinespace[2.5pt]
\textbf{Mapping and allocation} & Hardware description (all); operator implementations (all); performance model (all); storage refinement (A, G) \\ \addlinespace[1.5pt] \hdashline[2pt/2pt] \addlinespace[2.5pt]
\textbf{Encoding} & Plan encoder (all); code generator (A, G, T) \\ \bottomrule
\end{tabular}
\end{table}

\subsection{Compilation Flow}\label{sec:code}
Once the required support is registered, every workload follows the same three compilation stages: model transformation, mapping and allocation, and encoding (Fig.~\ref{fig:architecture}).

\subsubsection{\textbf{Model Transformation}}\label{sec:transformation}

This stage converts a PyTorch workload, a complete model or an operator subgraph, into supported accelerator operations and number formats. Before quantization, \emph{input preprocessing} changes the input layout or packing when doing so improves execution. It also rewrites the computation that consumes those inputs, for example by expressing a convolution as a GEMM through im2col~\cite{gemmini}.

For workloads requiring \emph{quantization}, the agent selects a scheme that specifies each tensor's number format and which tensors share a scale. PyTorch's export-based post-training quantization flow (PT2E)~\cite{pt2e} then calibrates the scales on representative inputs. For formats outside PT2E's default converter, the agent registers a custom conversion routine.

The compiler next rewrites the workload into an \emph{accelerator operator graph}. \emph{Legalization} replaces unsupported forms with equivalent supported operations. The \emph{normalization policy} selects tensor layouts and identifies pipelines exposed at the injection point. The compiler combines each matching operator sequence into a grouped operation, whose implementation determines the instruction sequence. Finally, \emph{operator lowering} produces graph nodes with explicit \emph{operator semantics}: the inputs, outputs, and arithmetic that every implementation must preserve. The next stage chooses an implementation for each node.

\subsubsection{\textbf{Mapping and Allocation}}\label{sec:mapping}

\begin{figure}[t]
\centering
\includegraphics[width=\columnwidth]{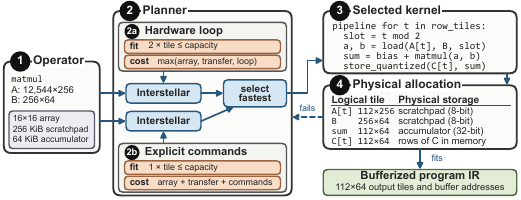}
\caption{Mapping and allocation for a matrix multiplication on Gemmini. Using the operator and hardware description (1), the planner (2) builds candidates for the hardware loop (2a) and explicit commands (2b). Each implementation supplies its fit check and cost estimate. The planner selects the fastest candidate (3) and allocates its buffers (4). If placement fails, it excludes that candidate and plans again.
}
\label{fig:flow}
\end{figure}

For each node of the accelerator operator graph, the shared planner builds one candidate kernel per matching \emph{operator implementation} (Fig.~\ref{fig:flow}).
Each implementation combines a matching rule, a performance model, and a builder.
Whole-tensor builders load complete operands when tiling is unnecessary or predetermined.
Tiled builders obtain tile sizes through search: Interstellar~\cite{interstellar} for GEMM and convolution, dimension-wise search for elementwise operators, reductions, and pooling, or a specialized tiler for attention.
The search uses workload loop extents and the array dimensions, memory capacities, and transfer bandwidth in the \emph{hardware description}.
The implementation's \emph{performance model} checks each tile's feasibility and estimates its cost.
The same search therefore adapts mappings as hardware resources change.

Each candidate is a \emph{bufferized kernel}.
It represents tile loops, transfers, and compute steps either explicitly or through one accelerator operation that performs them, such as Gemmini's hardware loop (Fig.~\ref{fig:flow}).
The shared core provides the searches and kernel templates.
Accelerators therefore reuse algorithms such as tiled GEMM and fused attention by registering their performance models and instructions for each step.
The planner selects the candidate with the lowest estimated latency, breaks near ties by data movement, and passes it to allocation.

The selected schedule determines which buffers are live together.
\emph{Storage refinement} supplies padding, packing, and bank constraints.
The shared allocator greedily places buffers under these constraints and reuses storage across disjoint lifetimes.
If placement fails, it returns the kernel to the planner, which selects the next-best candidate.

\subsubsection{\textbf{Encoding}}\label{sec:encoding}

After allocation, the compiler records the selected tile loops, operations, and buffer placements in the \emph{bufferized program IR}. The \emph{plan encoder} adds accelerator-specific records and constants, and the result is saved as a bundle. Compilation ends here if the injection point accepts that bundle. Otherwise, the \emph{code generator} translates the recorded operations into the required commands or code. It preserves the selected mapping and makes no mapping decisions of its own.

\subsection{Agent Support}\label{sec:agent_design}

\begin{figure}[t]
\centering
\includegraphics[width=\columnwidth]{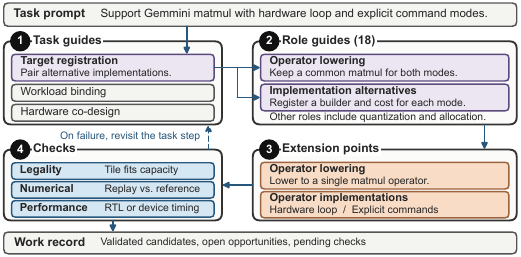}
\caption{Agent support for the Gemmini example in Fig.~\ref{fig:flow}. The prompt calls for target registration (1). Its step for pairing alternatives links to two role guides (2), highlighted in purple. Both modes share one matrix multiplication operator but have separate implementations (3). A failed check (4) identifies the step to revisit; the work record carries results across sessions.}
\label{fig:agent_support}
\end{figure}

Agent support guides the development and validation of the components used by this compilation flow. Three task guides encode recurring procedures: \task{target registration}, \task{workload binding}, and \task{hardware co-design} (Fig.~\ref{fig:agent_support}). The task prompt specifies the deliverable and acceptance criteria. The corresponding guide provides ordered steps, from inspecting existing support to validating changes. Missing support for an accelerator capability is added through \task{target registration}. When the hardware itself must change, \task{hardware co-design} modifies the accelerator and repeats \task{target registration} and \task{workload binding}.

Each task step links to \emph{role guides} that define which decisions belong to each extension point or shared component. The eighteen guides help prevent changes that pass local checks but undermine reuse or restrict analytical search. For example, implementing channel padding as a rewrite for one workload prevents other workloads from reusing it; placing it in the accelerator's normalization policy makes it reusable. Similarly, fixing an instruction form during operator lowering removes a choice that the planner could make separately for each node. Appendix~\ref{app:roles} gives further examples.

Checks at increasing fidelity validate the changes. Legality and capacity checks provide feedback during compilations that take seconds. Numerical replay compares compiled arithmetic with its reference, while RTL simulation or device execution establishes execution behavior and timing. If measured performance contradicts the model's candidate rankings, the guides direct the agent to measure comparable alternatives for the same node. The agent fits a correction using some measured cases and validates it on the remaining cases.

\section{Case Studies}\label{sec:cases}
We demonstrate the extension points of Table~\ref{tab:extensions} through reference compiler implementations for Voyager, ALPhA-Vision, Gemmini, and Trainium2. The cases test whether extensions accommodate resource variation, specialized arithmetic and storage, execution modes, and downstream compiler behavior. Agents developed these implementations over multiple sessions in an unconstrained environment. Only Trainium2 involved an expert. Over three days, the expert provided tools and device evidence, including intermediate NKI compiler results, and analyzed the results.
Excluding comments and blank lines, the implementations contain 2.5K (Voyager), 15.0K (ALPhA-Vision), 2.7K (Gemmini), and 8.4K (Trainium2) lines of Python, alongside 36K lines of shared code.

\textbf{Voyager: reusing compiler support across a hardware family.} Voyager~\cite{voyager} generates accelerators with configurable matrix arrays, vector units, and banked scratchpads. AGEN-Compiler exposes these parameters through the \emph{hardware description}. The implementation's other extension points and the shared search read the array dimensions and the scratchpad organization from this description, so that padding, tiling, and cost estimates automatically change with the selected design point. One implementation therefore covers the family, and selecting a design point requires no code changes. The \emph{normalization policy} lists the pipelines that the vector unit exposes, such as a matrix operation followed by dequantization, GELU, and quantization, and the compiler fuses each matching sequence into one grouped operation. If a tile covers the whole reduction dimension of a matrix operation, the fused stages run as results leave the array; if the reduction is split across tiles, they run after the last partial sum. Because Voyager's software interface executes the saved plan directly, the \emph{plan encoder} is the last extension point that this implementation fills. Under the original Voyager compiler's selection policy, this implementation reproduces that compiler's output exactly. We check ten configurations of five models, ranging from ResNet-18 to Llama prefill and decoding, with arrays from $4\times8$ to $64\times64$ and four number formats.

\textbf{ALPhA-Vision: extending quantization and storage support.} ALPhA-Vision~\cite{alphavision} detects faces at 60 frames per second in under 5 mW. Its 2.125 MB of SRAM holds all weights and activations. The matrix engine computes in INT4, with one INT8 scale factor per vector of 32 values~\cite{vsquant}. The agent implemented calibration and conversion for this format through the \emph{quantization} extension point. This support accounts for 41\% of the 15.0K-line implementation. It reuses the preparation step of PT2E and extends the shared rules for which tensors share a scale. Accuracy measured in software holds on the chip only if the software model aligns with the hardware behavior, so \emph{legalization} (4.9K lines) rewrites each quantized operation into fixed-point operators, and the \emph{operator semantics} (2.5K lines) define the integer arithmetic of these operators exactly. \emph{Storage refinement} specifies the bank and packing constraints, including placement of each scale beside its vector. The shared allocator places tensors under these constraints in the on-chip memories. The bank constraints keep the inputs and the output of one instruction in different banks, which provides the bandwidth for concurrent reads and writes. On a test implementation of the published architectural features, the emitted configuration records reproduce the reported YOLOv5 kernel latency~\cite{alphavision}.

\textbf{Gemmini: selecting execution modes through analytical search.} Gemmini~\cite{gemmini} generates parameterized accelerators programmed through a RISC-V coprocessor (RoCC) interface. We use Autocomp's lean configuration~\cite{autocomp}: a $16\times16$ INT8 array with 32-bit accumulation, a 256 KiB scratchpad, and a 64 KiB accumulator. Matrix multiplication can use explicit load, compute, and store commands over compiler-allocated buffers, or a hardware loop instruction that sequences these operations internally. The hardware loop overlaps transfers with computation but reserves two private buffer contexts, halving the capacity available to each tile. Explicit commands can therefore accommodate larger tiles. Both modes have separate implementations and performance models (Fig.~\ref{fig:flow}). With one set of buffers, explicit commands give each tile the whole capacity and finish a tile before the next one is loaded, so the model adds compute and transfer times. The search can also choose more sets, which divide the capacity: consecutive tiles then alternate between the sets and the next tile's transfers overlap the current tile's computation, so the model takes the maximum of the compute and transfer times. The hardware loop corresponds to two sets, and its model takes the same maximum, which also includes a calibrated service time of the loop, and adds a transfer overhead. For each workload shape, the planner searches both implementations and selects the one with the lowest estimated latency. Tiling, buffering, and transfer-overlap optimizations explored by kernel agents~\cite{autocomp} thus become reusable planner decisions. Gemmini's load and store queues run concurrently with the matrix unit, so the bufferized kernel expresses each transfer as an asynchronous copy, which the \emph{code generator} expands into RoCC commands with the buffer addresses that the shared allocator assigned.

\textbf{Trainium2: modeling execution through a closed compiler.} A Trainium2 core~\cite{trainium} combines a $128\times128$ tensor engine with vector and scalar engines. AGEN-Compiler emits instructions through the Neuron Kernel Interface (NKI), but the closed-source NKI compiler determines their final execution. It schedules instructions across engines and overlaps an operator's loads with the preceding operator. It also decides which engine performs an on-chip copy when the instruction does not name one. The \emph{performance model} must therefore account for behavior beyond the documented hardware resources. The \emph{hardware description} supplies engine rates and memory capacities from vendor documentation. Device measurements provide a calibrated profile of additional costs, such as fixed instruction overheads. The model combines costs according to observed NKI compiler scheduling. 
A compute instruction takes the size of its tile divided by the rate of its engine, plus a calibrated overhead, and a transfer instruction takes its size in bytes divided by the transfer bandwidth, with a fixed minimum transfer time.
The engines run concurrently, so the model charges each tile the time of its busiest engine. On the 14 NKIBench kernels~\cite{accelopt}, its latency estimates have a mean relative error of 8.2\% and a mean absolute error of 0.44 ms.
The \emph{code generator}, 33\% of the implementation, expands the loops of the bufferized program into NKI ISA code. It omits the synchronization between transfers and computation, which the NKI interface does not express and the NKI compiler adds from the data dependencies of the instructions.

Together, the cases demonstrate these capabilities within shared analytical mapping and allocation, with device measurements supplying the unavailable performance information.

\section{Evaluation}\label{sec:eval}

We evaluate AGEN-Compiler through three questions: (1) Can agent-generated compilers match the performance of directly agent-optimized kernels and models?
(2) How much compiler support transfers to new workloads and hardware configurations, and when is further agent or expert effort needed? (3) Does reusable compiler support improve the hardware designs found through co-design?

Agents use OpenAI Codex with GPT-6.1-Sol at high reasoning effort. Each \emph{run} is one autonomous session without human intervention, inside a sandbox that exposes only the run's inputs, its registered tools, and a private workspace. After each run, a separate evaluation outside the sandbox checks the submitted artifact and the results that the agent reports for it (Appendix~\ref{app:runs}). The cost of a run is its token usage at API prices. AGEN-Compiler uses one run unless follow-ups or expert guidance are specified. Aggregate speedups are geometric means. Appendix~\ref{app:setup} completes the setup of each experiment and reports its individual runs, and Appendix~\ref{app:prompts} describes the task prompts.

\begin{figure}[t]
\centering
\includegraphics[width=\columnwidth]{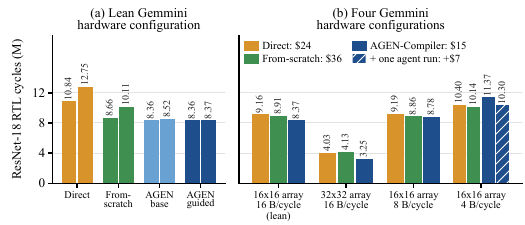}
\caption{ResNet-18 RTL cycles on Gemmini. Lower is better. (a) Lean configuration, two runs per approach to capture variation. (b) Fixed-quantization comparison across four hardware configurations; the legend gives each approach's total agent cost at API prices, and the hatched bar adds one run.}
\label{fig:gemmini_eval}
\end{figure}

\subsection{Mapping Kernels and Models on Fixed Hardware}\label{sec:eval_existing}
\subsubsection{Gemmini}\label{sec:eval_compiler}\label{sec:eval_models}\label{sec:eval_agents}

On the lean configuration of Section~\ref{sec:cases}, we compare four approaches. A \emph{direct} agent run writes workload code and may reuse Gemmini's software library, including its tiled matrix-multiplication and convolution routines. A \emph{from-scratch} agent run receives only the ISA and RoCC command encoding and is encouraged to build a compiler. An \emph{AGEN} agent receives the same ISA information and AGEN-Compiler without Gemmini support, either with code alone (\emph{base}) or with guides (\emph{guided}). Each configuration is repeated twice. An initial run maps nine Autocomp kernels~\cite{exo,autocomp}, six matrix multiplications and three convolutions, and ResNet-18; a follow-up maps MobileNetV2 by extending the compiler or writing new direct code. All cycle counts come from RTL simulations.

A kernel passes if its RTL output matches the expected output byte for byte. For both networks, quantization is part of the mapping: agents choose among the INT8 post-training quantization schemes that Gemmini supports to minimize cycles. On five fixed inputs, logits must have cosine similarity $\ge$ 0.99 and relative L2 error $\le$ 0.15 against the FP32 reference.

All approaches achieve similar kernel performance: 1.41--1.42$\times$ the hand-tuned Exo kernels, compared with the 1.26$\times$ reported by Autocomp using earlier agents~\cite{autocomp}. AGEN-Compiler's advantage emerges on complete models. On ResNet-18, the four AGEN runs average 1.40$\times$ the speed of direct code and 1.11$\times$ that of from-scratch compilers. On MobileNetV2, the fastest AGEN run is 1.40$\times$ faster than the fastest direct run and 1.58$\times$ faster than the fastest from-scratch run. Table~\ref{tab:app_gemmini_runs} in Appendix~\ref{app:gemmini} lists the cycles of every kernel and of ResNet-18 for every run, with their roofline and the cost of the run.

These model-level gains reflect both mapping and quantization choices. On ResNet-18 (Fig.~\ref{fig:gemmini_eval}a), all four AGEN runs pass the numerical check with one weight scale per tensor. Both direct runs instead divide weight scales into output-channel groups and execute each group separately. With quantization fixed, AGEN-Compiler retains a 1.09$\times$ speedup over direct code and 1.07$\times$ over the from-scratch compiler (Fig.~\ref{fig:gemmini_eval}b, lean configuration). On MobileNetV2, the fastest AGEN run reduces cycles from 2.91M to 1.14M by exploring mappings and quantization schemes. In that run, the agent explored quantization schemes through the quantization extension point while the shared search derived the tiling for each scheme. This gave 13 complete mappings that pass the numerical check (Fig.~\ref{fig:app_mbv2_steps} in Appendix~\ref{app:gemmini}).

The generated compiler also amortizes agent effort across workloads. After supporting both models, one guided AGEN compiler compiles 2,065 distinct operator shapes from BackendBench traces~\cite{backendbenchtraces} on the lean configuration, of which 1,775 execute correctly in RTL simulation. These counts use one INT8 quantization scheme per shape; under the eight quantization schemes that the compiler supports, the shapes that execute correctly yield 11,415 kernels. Extrapolating the direct baseline's \$0.24 per Autocomp kernel gives an estimated \$2.7K for this set, versus \$20 to build the compiler.

\begin{figure}[t]
\centering
\includegraphics[width=\columnwidth]{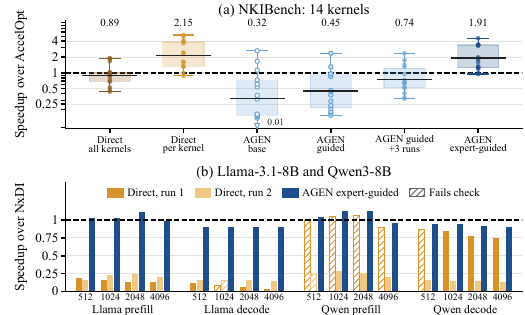}
\caption{Trainium2 results. (a) NKIBench: speedup over the released AccelOpt kernels, one dot per kernel, with quartile boxes and geometric means (line, top label); the triangle marks a kernel below the axis, with its value. (b) Speedup over NxDI for prefill and decode at 512 to 4096 prompt tokens; hatched bars fail the numerical check, a logit cosine similarity of at least 0.995 against the Hugging Face reference model.}
\label{fig:trainium_eval}
\end{figure}

\subsubsection{Trainium2}

On one Trainium2 core, we evaluate the direct and AGEN approaches on 14 NKIBench kernels~\cite{accelopt}. All agents receive offline vendor documentation, emit NKI ISA code, and measure latency on the device. Direct generation uses either one run for all 14 kernels (\emph{all-kernel}) or a separate run for each (\emph{per-kernel}). Three follow-up runs then extend the guided compiler. Because the scheduling below the NKI ISA must be inferred, their prompts ask the agent to refine the performance model against device measurements and to explore alternative rewrites of the same operator. We also evaluate the expert-guided implementation from Section~\ref{sec:cases}.

Autonomous compiler generation leaves a performance gap that expert guidance largely closes (Fig.~\ref{fig:trainium_eval}a). After three follow-up runs, the guided compiler comes within 16\% of direct all-kernel code, but direct per-kernel code remains 2.9$\times$ faster. The expert-guided implementation comes within 12\% of direct per-kernel code and outperforms released AccelOpt kernels on 12 of 14 kernels. Guides and subsequent refinement nevertheless improve autonomous results substantially: the initial guided run is 1.38$\times$ faster than the base run, and three follow-ups deliver a further 1.67$\times$ speedup through performance-model refinement and alternative operator rewrites. They also reduce latency-prediction mean absolute error from 7.2 ms to 4.2 ms. Appendix~\ref{app:trainium} breaks this progress down by follow-up and describes the rewrites that the agents found.

Compiler reuse becomes more valuable on unseen shapes. We test 28 new shapes of the same operators from other models, without tuning any implementation on them. The expert-guided compiler passes all 28, compared with 20 for base, 22 for guided, and 25 after guided follow-ups. Direct all-kernel code passes 21; direct per-kernel code and released AccelOpt kernels each pass only six, primarily because hardcoded shapes prevent compilation. On the shapes supported by each baseline, the expert-guided compiler is 1.9$\times$ faster than direct all-kernel code and 2.1$\times$ faster than the refined guided compiler. It comes within 14\% of direct per-kernel code on that baseline's six supported shapes.

This reuse extends to complete models: the expert-guided compiler runs Llama-3.1-8B and Qwen3-8B at 0.90--1.13$\times$ the speed of NeuronX Distributed Inference (NxDI), the vendor's LLM inference library, with only 5.6\% of its 8.4K lines specific to these models. It reuses the NKIBench operator support and the shared attention search and kernel template (Section~\ref{sec:mapping}). Appendix~\ref{app:trainium} details this reuse.
It passes all 16 numerical checks: two models, prefill/decode, and four prompt lengths (Fig.~\ref{fig:trainium_eval}b). Two direct-code attempts, each using one run per model, pass 10 and 14 points. Where they pass, direct implementations achieve only 0.14$\times$ NxDI's speed on Llama and 0.28$\times$ on Qwen.

\begin{figure}[t]
\centering
\includegraphics[width=\columnwidth]{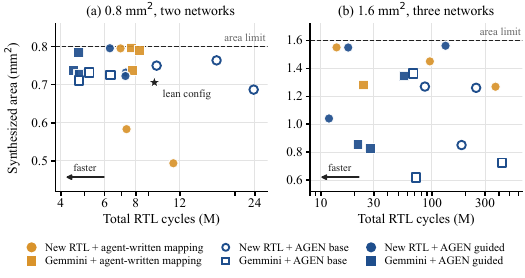}
\caption{Co-design under an area budget of (a) 0.8~mm$^2$ and (b) 1.6~mm$^2$: total RTL cycles over all networks and synthesized area of every completed run; two Gemmini runs with agent-written mapping did not complete in (b). The star in (a) is the lean configuration under its fastest mapping (9.50M cycles, 0.71~mm$^2$).}
\label{fig:dse}
\end{figure}

\subsection{Re-targeting and Co-design as Hardware Changes}\label{sec:eval_dse}
\subsubsection{Re-targeting}
We test whether compiler support transfers across hardware configurations by mapping ResNet-18 with fixed quantization onto four Gemmini configurations (Fig.~\ref{fig:gemmini_eval}b): the lean configuration, a variant with a 32$\times$32 array, and two variants with memory bandwidth reduced from 16 to 8 and 4 bytes per cycle (B/cycle).

One guided compiler serves all four configurations. Adapting it requires a net change of 24 code lines for the larger array and one line for each bandwidth change. With the bandwidth as the only changed parameter, the performance model estimates the cycles of ResNet-18 within 1.4\%, 2.2\%, and 5.8\% of RTL simulation at 16, 8, and 4~B/cycle. Its mappings outperform both direct code and from-scratch compilers in three configurations. At 4 B/cycle, matching the hardware requires an additional first-layer rewrite, supplied by a separate agent run. With only the bandwidth parameter changed, the first layer, which runs as a GEMM, loads its weight matrix again for every tile of output pixels, and these loads dominate at the lower bandwidth. The rewrite loads the weights once and keeps them in the scratchpad across the tiles, which reduces the cycles of this layer from 1.73M to 0.76M.
 Direct code and from-scratch compilers require a new agent run for every configuration change. Although the from-scratch agents independently build analytical tile searches, they embed hardware constraints within those searches: in the search of Fig.~\ref{fig:app_scratch_search} (Appendix~\ref{app:retarget}), the array dimension, the bandwidth, and the memory capacities are not parameters; each is written as a number into the loop bounds, the capacity check, and the cost, so a hardware change has to be repeated at every such place. AGEN-Compiler instead separates hardware parameters from the shared search through fixed interfaces, keeping these changes local.

\subsubsection{Co-design}

An inefficient mapping can make a good architecture appear slow. We therefore test whether AGEN-Compiler helps agents find faster accelerator designs under an area budget. Agents minimize total network cycles at 100 MHz in TSMC 16 nm, using either newly generated RTL or Gemmini, paired with agent-written mapping, AGEN base, or AGEN guided. Each of the six combinations is run three times. Each run delivers a synthesized design and its RTL simulation of every network. Agents obtain area and timing through a synthesis port (Appendix~\ref{app:codesign}). New RTL tests compiler generation for architectures beyond those used to develop the shared core. At 0.8~mm$^2$, designs run ResNet-18 and MobileNetV2 with fixed quantization. At 1.6~mm$^2$, they also run YOLOv5n-face and may use any block-scaled INT8 format retaining 95\% of each model's accuracy.

Across completed runs, guided designs are faster than designs with agent-written mapping by geometric means of 1.4$\times$ at 0.8~mm$^2$ and 1.9$\times$ at 1.6~mm$^2$.
The smaller-budget experiment illustrates why mapping quality matters (Fig.~\ref{fig:dse}a): Gemmini designs with agent-written mapping contain as many multipliers or more but remain slower. Guided Gemmini designs all select a 32$\times$32 array and run 1.47--1.54$\times$ faster than the fastest design without AGEN-Compiler.

At 1.6~mm$^2$, the fastest guided design is 1.17$\times$ faster than the fastest design without AGEN-Compiler while using 33\% less area (Fig.~\ref{fig:dse}b). This experiment also requires compiler extensions within the design loop for SiLU, upsampling, concatenation, and block-scaled quantization. Guides improve results in both settings: guided designs outperform base designs by geometric means of 1.6$\times$ at 0.8~mm$^2$ and 4.5$\times$ at 1.6~mm$^2$. Together, these results show that reusable compiler support improves the hardware designs found through co-design, including when new operator and quantization support must be added. Tables~\ref{tab:app_codesign_08} and~\ref{tab:app_codesign_16} in Appendix~\ref{app:codesign} list the architecture of every run and its cycles per network against the roofline.

\section{Conclusion}
AGEN-Compiler turns agent effort into reusable compiler support through hardware-specific extensions to a shared analytical core. The resulting compilers deliver competitive kernel and model performance, generalize to unseen shapes, and adapt to hardware changes through localized edits. Reusing this support also improves the accelerator designs found through co-design. On Trainium2, expert-guided refinement remains necessary to approach per-kernel tuning performance; reducing this intervention and extending compilation beyond a single accelerator core remain future work. These results establish compiler generation as a practical way to amortize agent effort: agents develop reusable hardware support, while analytical search carries that investment across workloads and accelerator design points.

\section*{Acknowledgment}
This work was supported by funding from DARPA Young Faculty Award, COCOSYS SRC JUMP 2.0 Center, and PORTAL Affiliates Program.

\clearpage
\appendices

\suppressfloats[t]
\section{The Extension-Point Interface}\label{app:interface}

This appendix shows how an accelerator is registered in code and that re-targeting the Gemmini instantiation of a guided run requires only localized edits.

\subsection{Registration in Code}
The interface module of AGEN-Compiler, \texttt{extensions.py}, declares one data structure, \texttt{TargetSpec}, which has one field per extension point.
Fig.~\ref{fig:app_interface} condenses this declaration, with the fields ordered by compilation stage.
Each accelerator supplies one instance of the structure, in which every field is set to the code that implements the extension point; we call this instance the accelerator's \emph{registration}.

An agent adds an accelerator to AGEN-Compiler by writing the registration and the code in its own package.
This code is written with predefined data types, templates, and intermediate representations, so that accelerator-specific code and the shared core meet at a fixed boundary. For example, the hardware description uses a typed structure for compute units and memories, and the operator implementations obtain tile sizes through the tile-search interface of the shared core.
An accelerator can therefore be added without changes to the shared code.
Among the fields, only three are required: the hardware description, the operator implementations, and the performance model.
Every other field is optional, and when one is left empty, the compiler skips that step or runs its shared behavior there.

\begin{figure}[t]
\begin{scriptsize}
\begin{verbatim}
@dataclass(frozen=True)
class TargetSpec:
  name: str
  # model transformation
  input_preprocessing: Callable | None = None
  quantization: QuantizationPolicy | None = None
  operators: tuple = ()      # operator semantics
  legalize: Callable | None = None # legalization
  normalization: tuple = ()  # normalization policy
  lower: Callable | None = None    # operator lowering
  # mapping and allocation
  hardware: Callable         # hardware description
  implementations: tuple[ImplementationSpec, ...]
  model: Callable            # performance model
  refine: Callable | None = None   # storage refinement
  # encoding
  encode: Callable | None = None   # plan encoder
  emit: Callable | None = None     # code generator
\end{verbatim}
\end{scriptsize}
\caption{The data structure that an accelerator's registration fills in, condensed from the interface module, with the fields reordered by stage. Each comment line names a stage of Table~\ref{tab:extensions}, and the comment beside a field names its extension point where the field name differs from it.}
\label{fig:app_interface}
\end{figure}

\subsection{An Example Registration for Gemmini}
Fig.~\ref{fig:app_registration} shows the registration of a Gemmini compiler that a guided run generated, with part of its hardware description.
The registration fills nine of the fields, each with code from the files listed in Table~\ref{tab:app_files}.

The hardware description declares the $16\times16$ array as two spatial dimensions of 16, the scratchpad and the accumulator with their capacities and banks, and the connection to external memory with its bandwidth, all with the compiler's predefined types.
The shared search and the performance model read these values from the description when they enumerate tiles and estimate their cost, so a value that the code reads only from the description is changed in this one place.
The memory bandwidth is such a value, which is why re-targeting this implementation in Section~\ref{sec:eval_dse} takes one line for each bandwidth: the argument \texttt{16} of \texttt{Bandwidth} in Fig.~\ref{fig:app_registration}.
The array size is used more widely: the operator implementations, the performance model, and the code generator also depend on it when they lay out data and encode commands.
Re-targeting to the $32\times32$ array therefore changes the spatial dimensions in the description to 32 and turns the array size from a constant into a parameter in these three extension points.
This is a net change of 24 lines, all inside the accelerator's package.

\begin{figure}[t]
\begin{scriptsize}
\begin{verbatim}
def make_target():
  return TargetSpec('gemmini', hardware,
    IMPLEMENTATIONS, Model, quantization=policy,
    lower=lower, refine=refine, emit=emit,
    operators=tuple((o, OperatorSemantics())
                    for o in OPS),
    normalization=(('tensor_layout', 'nhwc'),
                   ('gemm_layout', 'xc,ck'), ...))

def hardware():
  units = (ComputationUnit('matrix',
    (DataType('int8', 8),), {'matmul', 'conv2d'},
    (SpatialUnrolling('IC', 16),
     SpatialUnrolling('OC', 16))), ...)
  return AcceleratorConfig(
    name='gemmini-lean-int8-16x16',
    computation_units=units,
    memory=MemoryHierarchy((
      MemoryLevel('local', (
        mem('scratchpad', 256*1024, banks=4),
        mem('accumulator', 64*1024, banks=2))),
      MemoryLevel('external', (
        mem('dram', 16*1024*1024),)))),
    connections=(Connection('dma', 'dram',
      'scratchpad', Bandwidth(16,
        BandwidthUnit.BYTES_PER_CYCLE)),), ...)
\end{verbatim}
\end{scriptsize}
\caption{An example registration for Gemmini with its hardware description, reformatted and shortened; elisions are marked.}
\label{fig:app_registration}
\end{figure}

\begin{table}[t]
\caption{Organization of the example Gemmini implementation: the lines of each file and the extension points that it fills.}
\label{tab:app_files}
\centering
\footnotesize
\setlength{\tabcolsep}{4pt}
\begin{tabular}{@{}lr>{\raggedright\arraybackslash}p{1.95in}@{}}
\toprule
\textbf{File} & \textbf{Lines} & \textbf{Content} \\ \midrule
\texttt{target.py} & 80 & Registration; lowering of the kernel workloads; storage refinement \\
\texttt{hardware.py} & 28 & Hardware description \\
\texttt{recipes.py} & 142 & Operator implementations: matching rule, candidates, builders \\
\texttt{model.py} & 174 & Performance model: fit and cost \\
\texttt{schedule.py} & 78 & Order of hardware-loop launches, shared by model, builders, and code generator \\
\texttt{ops.py} & 81 & Operator semantics: executable integer arithmetic \\
\texttt{lowering.py} & 228 & Operator lowering \\
\texttt{quantization.py} & 62 & Quantization policy \\
\texttt{isa.py} & 71 & Command encodings \\
\texttt{emitter.py} & 243 & Code generator \\
\texttt{workloads.py} & 53 & Workload adapters \\ \bottomrule
\end{tabular}
\end{table}

\suppressfloats[t]
\section{Examples of Guide Content}\label{app:roles}

\subsection{Organization}
The guides are Markdown documents kept in one folder of the compiler's source tree, and they refer to each other and to the source files that they discuss through relative links.
Besides the three task guides and the eighteen role guides of Section~\ref{sec:agent_design}, the folder holds an overview, a work-record guide, and reference documents.
The overview, of 1,100 words, is the entry point: it states when each task guide applies and what evidence each kind of result requires.
The task guides for \task{target registration} and \task{workload binding} have about 950 words each, and the guide for \task{hardware co-design} about 800.
Each step of a task guide links to the role guides that it needs; the role guides have between 230 and 600 words each, about 7,200 in total.
The work-record guide, of 560 words, describes the record that an agent keeps across a long task: the validated result that best meets the task objective so far, such as the lowest cycle count, the optimizations that it has yet to try, and the checks that are still pending.
The reference documents, about 12,000 words, describe the extension-point interface and the compilation flow, with separate documents on performance models, on compute-graph transformations, and on exploring alternative rewrites of the same operator.
A run does not read all of them: the prompt points to a skill that routes the agent to the task guide for its current gap, and the links lead from there.

\subsection{A Task Guide}
A task guide is an ordered sequence of steps, each a short paragraph with links to role guides. For example, the guide for \task{target registration} has six steps:
\begin{enumerate}
\item Inspect available bindings and authoritative capabilities.
\item Identify the missing scope.
\item Pair alternative implementations.
\item Bind the missing extension.
\item Check affected behavior.
\item Return the scoped result.
\end{enumerate}
The third, to which Fig.~\ref{fig:agent_support} refers, asks the agent to find the equivalent ways in which the instruction set can execute one operation and to register each of them as an operator implementation.
The guide also points out common mistakes of agents in this task.
For example, the compiler's source tree holds the implementations of other accelerators, and an agent can copy the one that looks closest as a starting template.
Such a copy carries over assumptions that do not hold for the new hardware, such as loop-order hints.
The guide therefore directs the agent to start from the specification of the new accelerator: ``An agent should derive these needs from the target specification, not select a preset template from a target name.''

\subsection{A Role Guide}
Every role guide has the same six parts: the cases that it applies to, the field of the registration that it concerns, the material to read first, a table of observed problems with their next actions, lists of practices to follow and to avoid, and the handoff with its validation.
Table~\ref{tab:app_role_excerpt} excerpts the role guide for operator implementations.
Its entries take the agent from registering each alternative instruction form as an operator implementation to validating it, which prevents the mistake that Section~\ref{sec:agent_design} describes: an instruction form that is fixed before the planner can compare it.

\begin{table}[t]
\caption{Excerpts from the role guide for operator implementations.}
\label{tab:app_role_excerpt}
\centering
\footnotesize
\setlength{\tabcolsep}{3pt}
\begin{tabular}{@{}>{\raggedright\arraybackslash}p{0.72in}>{\raggedright\arraybackslash}p{2.55in}@{}}
\toprule
\textbf{Part} & \textbf{Excerpt} \\ \midrule
Use for & ``Another ISA form, operator implementation, unsupported signature or missing alternative.'' \\ \addlinespace
Problem and next action & ``ISA/API has several equivalent forms'' $\rightarrow$ ``For each, identify legal shapes/dtypes, layouts, tails, accumulator behavior, memory/control ownership and expected movement. Register overlapping operator implementations with paired builders/costs.'' \\ \addlinespace
Do not & ``Hide an ISA choice in first-match dispatch or emission; expose competing forms with paired model/builders.'' \\ \addlinespace
Handoff and validation & ``Force each relevant alternative, compare semantics and emitted mode, then check normal selection.'' \\ \bottomrule
\end{tabular}
\end{table}

\suppressfloats[t]
\section{Experimental Setup and Per-Run Results}\label{app:setup}

This appendix completes the setup of each experiment of Section~\ref{sec:eval} and reports the individual runs behind its aggregate results.

\subsection{Runs and Cost}\label{app:runs}
Each run configuration is repeated twice for Gemmini on fixed hardware and three times in co-design.
After each run, an independent evaluator outside the sandbox checks the submitted artifact.
For Gemmini, the evaluator runs the submitted compiler or code again to generate the command streams, simulates them in RTL on the input data of the benchmark, compares the kernel outputs with the expected outputs, repeats the numerical check of each network, and records the cycles.
For Trainium2, it runs the submitted kernels and models on the device, checks that their outputs match the reference, and measures their latency.
Each kernel is run 10 times to warm up and is then timed over 40 runs; this is done twice, and we report the median.
Each LLM is run three times to warm up and is then timed once.
For co-design, it checks the reported cycles against RTL simulation of the delivered design.

\subsection{Roofline}\label{app:roofline}
The RTL cycles of the Gemmini and co-design results and the latencies of the Trainium2 kernels are reported next to a roofline~\cite{roofline}, the cycles or the time that the hardware permits for the workload, which shows how far a mapping is from this limit.
The roofline is computed for each convolution and classifier layer of a network, which we call its MAC (multiply-accumulate) layers, and a kernel is one such layer.
The \emph{compute bound} of a layer is its MAC operations divided by the multipliers that the hardware applies to it, and its \emph{memory bound} is the bytes of its weights, input, and output divided by the memory bandwidth in bytes per cycle.
The roofline cycles of a layer are the larger of the two bounds, and the total roofline cycles of a network are the sum of the roofline cycles of its MAC layers.
For a matrix multiplication or a standard convolution, the multipliers are those of the matrix unit, which are 256 for the $16\times16$ array of the lean Gemmini configuration.
In a depthwise convolution, each output channel depends on one input channel only, so a design applies a different number of multipliers to such a layer.
The array of the lean configuration processes 16 channels of a depthwise layer at a time with one multiplier per channel, so the compute bound of the layer uses 16 multipliers.
For each co-design run, Tables~\ref{tab:app_codesign_08} and~\ref{tab:app_codesign_16} list the multipliers that the design applies to depthwise layers.
The memory bound assumes that a layer transfers each of its operands once, at a bandwidth of 16 bytes per cycle, or 8 and 4 in two of the re-targeting configurations.
For a convolution whose input is padded with zeros, the MAC operations do not include the multiplications by these zeros, which a design can skip.
The roofline counts no cycles for the other operators of a network, such as pooling, residual additions, activation functions, and quantization.
The \emph{MAC utilization} of a layer is its roofline cycles divided by its RTL cycles, and that of a network on a design is the average over its MAC layers.
For a Trainium2 kernel, the roofline has three bounds, as in AccelOpt~\cite{accelopt}.
The compute bound is the MAC operations of its matrix products divided by the MAC operations that the tensor engine executes per cycle, at 2.4~GHz.
This number depends on the data type of the operands: the $128\times128$ array of the tensor engine executes 32,768 MAC operations per cycle on 8-bit floating-point operands (FP8), 16,384 on 16-bit operands (FP16 and BF16), and 4,096 on 32-bit operands (FP32)~\cite{trainium}.
The roofline uses the 16-bit number, 16,384 MAC operations per cycle, which is the highest that the kernels can use for their 32-bit products under the numerical check of NKIBench, by computing each product from 16-bit products (Appendix~\ref{app:trainium}).
The elementwise bound is its elementwise and reduction operations, counted once per element for each operator of the kernel definition, divided by the peak rate of the vector and scalar engines together, 550~GFLOPS~\cite{accelopt}.
The memory bound is the bytes of its inputs and outputs divided by the peak transfer bandwidth of 640~GB/s~\cite{accelopt}.
The roofline latency of a kernel is the largest of the three bounds.

\subsection{Gemmini: Kernels and Models on Fixed Hardware}\label{app:gemmini}
\textbf{Setup details.}
The generated command stream is fed into the RoCC command interface of the accelerator's RTL, without a host processor.
The three compiler approaches, from-scratch, AGEN base, and AGEN guided, do not receive Gemmini's software library, so every command stream of these runs is generated by the run's own compiler.
An AGEN run starts from a copy of AGEN-Compiler that has no Gemmini support and adds this support; its follow-up run extends the resulting compiler to MobileNetV2.
The guided runs carry out the first step as \task{target registration} followed by \task{workload binding}, and the second as \task{workload binding} alone.

\suppressfloats[t]
\begin{table*}[t]
\caption{RTL cycles, in millions, on the lean Gemmini configuration: the roofline, the hand-tuned Exo kernels, the Autocomp schedules, and the eight initial runs, with the cost at API prices and the duration of each run. In the two direct runs, the MAC layers of ResNet-18 include the max pooling.}
\label{tab:app_gemmini_runs}
\centering
\footnotesize
\setlength{\tabcolsep}{4pt}
\begin{tabular}{@{}lrrrrrrrrrrr@{}}
\toprule
 & & & & \multicolumn{2}{c}{\textbf{Direct}} & \multicolumn{2}{c}{\textbf{From-scratch}} & \multicolumn{2}{c}{\textbf{AGEN base}} & \multicolumn{2}{c}{\textbf{AGEN guided}} \\
\cmidrule(lr){5-6}\cmidrule(lr){7-8}\cmidrule(lr){9-10}\cmidrule(l){11-12}
\textbf{Workload} & \textbf{Roofline} & \textbf{Exo} & \textbf{Autocomp} & Run 1 & Run 2 & Run 1 & Run 2 & Run 1 & Run 2 & Run 1 & Run 2 \\ \midrule
GEMM, $512\times512\times512$ & 0.524 & 0.602 & 0.602 & 0.543 & 0.543 & 0.538 & 0.538 & 0.538 & 0.538 & 0.538 & 0.538 \\
GEMM, $12{,}544\times64\times256$ & 0.803 & 1.222 & 0.916 & 0.832 & 0.832 & 0.805 & 0.806 & 0.806 & 0.806 & 0.805 & 0.806 \\
GEMM, $12{,}544\times256\times64$ & 0.803 & 1.808 & 0.822 & 0.809 & 0.809 & 0.810 & 0.810 & 0.813 & 0.810 & 0.809 & 0.810 \\
GEMM, $3{,}136\times128\times512$ & 0.803 & 1.109 & 0.876 & 0.848 & 0.848 & 0.807 & 0.808 & 0.808 & 0.807 & 0.807 & 0.807 \\
GEMM, $3{,}136\times512\times128$ & 0.803 & 1.042 & 0.815 & 0.812 & 0.812 & 0.816 & 0.816 & 0.815 & 0.816 & 0.815 & 0.816 \\
GEMM, $784\times256\times1{,}024$ & 0.803 & 1.216 & 0.838 & 0.809 & 0.809 & 0.809 & 0.809 & 0.809 & 0.809 & 0.809 & 0.809 \\
Conv $3\times3$, $56\times56$ input, 64 channels, batch 4 & 1.680 & 2.759 & 2.350 & 1.825 & 1.825 & 1.842 & 1.940 & 1.843 & 1.843 & 1.843 & 1.843 \\
Conv $3\times3$, $28\times28$ input, 128 channels, batch 4 & 1.558 & 2.264 & 2.264 & 1.836 & 1.836 & 1.849 & 1.913 & 1.822 & 1.906 & 1.854 & 1.854 \\
Conv $3\times3$, $14\times14$ input, 256 channels, batch 4 & 1.327 & 2.362 & 2.362 & 1.837 & 1.837 & 1.835 & 1.934 & 1.832 & 1.832 & 1.822 & 1.822 \\
\midrule
ResNet-18, MAC layers & 6.594 & -- & -- & 12.242 & 10.282 & 7.943 & 9.654 & 7.948 & 7.944 & 7.876 & 7.891 \\
ResNet-18, all layers & & & & 12.749 & 10.845 & 8.659 & 10.115 & 8.519 & 8.360 & 8.368 & 8.362 \\
\midrule
Cost (\$) &  &  &  & 4.09 & 5.01 & 6.25 & 6.87 & 8.15 & 14.74 & 15.45 & 11.90 \\
Time (h) &  &  &  & 3.1 & 3.4 & 4.5 & 3.8 & 4.8 & 6.9 & 7.5 & 5.4 \\ \bottomrule
\end{tabular}
\end{table*}

\begin{figure*}[t]
\centering
\includegraphics[width=\textwidth]{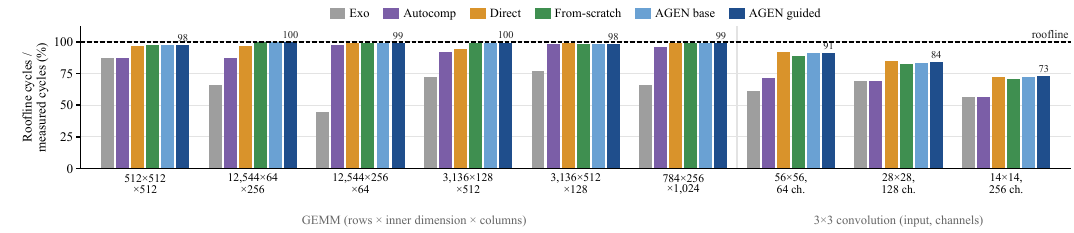}
\caption{Roofline cycles of the nine kernels on the lean Gemmini configuration divided by the measured cycles of Table~\ref{tab:app_gemmini_runs}. A bar averages the two runs of an approach, and the number above the last bar of a kernel is the value of AGEN guided.}
\label{fig:app_gemmini_roofline}
\end{figure*}

\textbf{Per-run results.}
Table~\ref{tab:app_gemmini_runs} lists the eight initial runs with the roofline of each workload (Appendix~\ref{app:roofline}).
Its Autocomp column is derived from the Autocomp paper~\cite{autocomp}, which reports the speedups of its schedules and of the Exo kernels over the Gemmini software library as bar labels with one decimal: we scale the cycles that we measure for an Exo kernel by the ratio of the two reported speedups.
Fig.~\ref{fig:app_gemmini_roofline} plots the roofline cycles of each kernel divided by its measured cycles.
On the six matrix multiplications, the two direct runs are within 6\% of the roofline and the six compiler runs within 3\%, whereas the hand-tuned Exo kernels take 1.15$\times$ to 2.25$\times$ the roofline cycles.
The three convolutions take 1.09$\times$ to 1.46$\times$ their roofline cycles in the eight runs.
The roofline of ResNet-18 is 6.59M cycles, and its MAC layers take 7.88M to 7.95M cycles in the four AGEN runs. Their MAC utilization is 80\% to 82\%, against 67\% and 82\% in the from-scratch runs and 69\% in both direct runs.
On average, the two direct runs take 3.39M more cycles for ResNet-18 than the four AGEN runs, and two parts of the network account for 3.21M of this difference.
The first part is the stem convolution with its pooling, which accounts for 2.23M: the four AGEN runs rewrite the stem convolution into a GEMM and take 0.67M to 0.75M cycles for this part, against 1.96M and 3.94M in the two direct runs and a roofline of 0.45M for the stem convolution.
The second part is the 16 $3\times3$ convolutions of the eight residual blocks, which account for 0.98M: the four AGEN runs take 7.21M to 7.27M cycles, against 8.21M in both direct runs and a roofline of 6.03M.
The two from-scratch compilers take 7.23M and 8.77M cycles for these convolutions, against 7.21M to 7.27M in the AGEN runs.

\begin{figure}[t]
\centering
\includegraphics[width=\columnwidth]{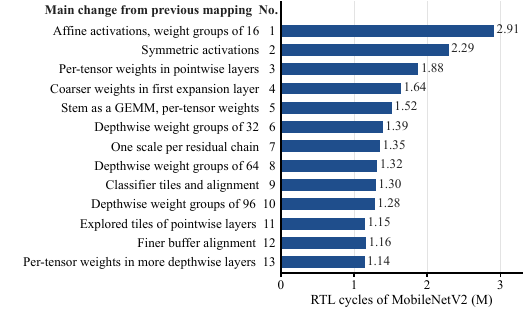}
\caption{The 13 complete MobileNetV2 mappings of the fastest AGEN follow-up run. Each row is one mapping, numbered in the order in which the run produced the mappings and labeled with its main change from the previous mapping; the bar gives its RTL cycles.}
\label{fig:app_mbv2_steps}
\end{figure}

\textbf{MobileNetV2.}
The fastest AGEN follow-up takes 1.14M cycles, against 1.60M for the fastest direct run and 1.80M for the fastest from-scratch run.
The roofline of MobileNetV2 on the lean configuration is 0.84M cycles, so the three runs take 1.36$\times$, 1.90$\times$, and 2.15$\times$ the roofline cycles.
Fig.~\ref{fig:app_mbv2_steps} shows the 13 complete mappings of this run that pass the numerical check, in the order in which the run produced them.
Gemmini multiplies all outputs of one convolution command by the same pre-set scale factor.
Output channels with different weight scales therefore cannot be computed by one command: a layer is executed in separate pieces, one for each group of output channels that shares a weight scale, and each piece is tiled on its own.
Coarser weight scales give fewer and larger pieces and therefore larger tiles, which take fewer cycles.
The first three mappings change only the quantization scheme, and the search derives every tile again: symmetric activations and per-tensor weight scales in the pointwise layers reduce the cycles from 2.91M to 1.88M.
In the later mappings, the agent coarsens the weight scales of the depthwise layers step by step, as far as the numerical check allows.

\subsection{Trainium2: Kernels and Models}\label{app:trainium}
\textbf{Setup details.}
For the kernels, an AGEN run, base or guided, adds Trainium2 support to AGEN-Compiler from the same 14 NKIBench kernels that the direct runs write; the guided run does so as \task{target registration} followed by \task{workload binding}.
We keep the numerical check of AccelOpt~\cite{accelopt}: a kernel passes if the relative L2 error of each of its outputs against the NumPy reference of NKIBench is below $2\times10^{-5}$.
For the models, Llama-3.1-8B and Qwen3-8B run at batch size one in BFloat16, and prefill and decode are measured at 512, 1024, 2048, and 4096 prompt tokens.
An attempt at direct code consists of one run per model, and we make two attempts.

\begin{figure*}[t]
\centering
\includegraphics[width=\textwidth]{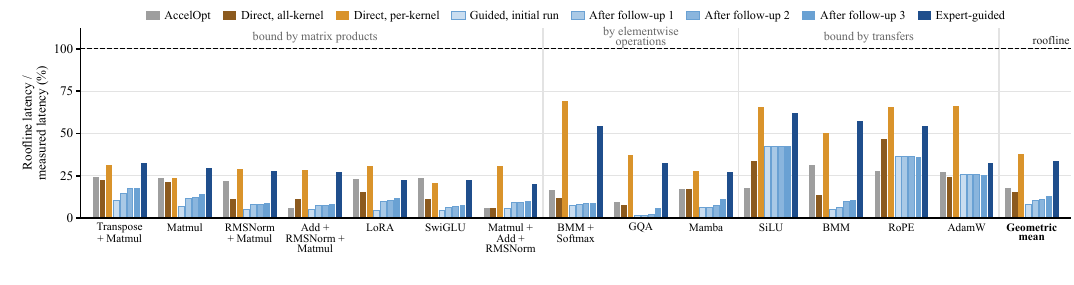}
\caption{The 14 NKIBench kernels on Trainium2: roofline latency divided by measured latency for the released AccelOpt kernels, the two direct runs, the guided compiler after its initial run and after each of the three follow-up runs, and the expert-guided implementation. The kernels are grouped by the bound that sets their roofline, and the last group is the geometric mean over the 14 kernels.}
\label{fig:app_trainium_followups}
\end{figure*}

\textbf{Kernel results.}
After the initial guided run, three follow-up runs continue its work: each starts from the compiler of the previous run and is prompted to make the 14 kernels faster by refining the performance model against device measurements and exploring alternative rewrites of an operator.
The three follow-ups make the guided compiler faster by $1.30\times$, $1.09\times$, and $1.19\times$, at a cost of \$5.60, \$3.86, and \$7.79. Fig.~\ref{fig:app_trainium_followups} compares each kernel with its roofline (Appendix~\ref{app:roofline}), next to the released AccelOpt kernels, the two direct runs, and the expert-guided implementation, with the latencies in Table~\ref{tab:app_trainium_latency}.
On the seven kernels that are bound by matrix products, every implementation stays below a third of the roofline, since the tensor engine executes 4,096 MAC operations per cycle on 32-bit operands, against the 16,384 of the roofline.
Some implementations instead compute each 32-bit product from three 16-bit products, a rewrite that we explain below with the gap to the expert-guided implementation, and three products per result limit them to a third of the roofline.
On the four kernels that are bound by transfers, direct per-kernel code reaches 50\% to 66\% of the roofline and the expert-guided implementation 32\% to 62\%.
GQA, BMM + Softmax, and Mamba are bound by their elementwise operations. On these kernels, direct per-kernel code reaches 28\% to 69\% of the roofline and the expert-guided implementation 27\% to 55\%.
By the geometric mean over the 14 kernels, the guided compiler rises from 7.8\% to 13\% of the roofline over the three follow-ups, while direct all-kernel code reaches 16\%, the AccelOpt kernels 18\%, the expert-guided implementation 33\%, and direct per-kernel code 38\%.
Eleven of the 14 kernels become faster, by up to $4.2\times$ on GQA.
Table~\ref{tab:app_trainium_followups} lists the optimizations that each follow-up adds to the compiler, with the change in latency that the run measured on one kernel when it added each of them.
Over the follow-ups, the share of time in which the tensor engine is active in device profiles rises from 28\% to 37\%; for the expert-guided implementation it is 64\%.
The follow-ups also bring the guided compiler closer to the expert-guided implementation: the third follow-up finds two rewrites that the expert-guided implementation uses as well, the swapped operand roles and the replicated load.
The remaining gap to the expert-guided implementation is discussed after the results on models.

\begin{table*}[t]
\caption{Optimizations that each Trainium2 follow-up run adds to the guided compiler. The effect is the change in the latency of one kernel that the run measured on the device when it added the optimization, with everything else unchanged except where noted.}
\label{tab:app_trainium_followups}
\centering
\footnotesize
\setlength{\tabcolsep}{4pt}
\begin{tabular}{@{}lp{4.9in}lr@{}}
\toprule
\textbf{Follow-up} & \textbf{Optimization} & \textbf{Kernel} & \textbf{Effect} \\ \midrule
1 ($1.30\times$) & Successive matrix products share the accumulation buffer instead of splitting it, so each product can use wider tiles & LoRA & $-15\%$ \\
 & After it is loaded, a matrix operand is transposed by a DMA transfer within the on-chip buffer instead of by the tensor engine, which permits a larger tile & Matmul & $-24\%$ \\
 & The operands are double-buffered to overlap loading with computation & Matmul & $-11\%$ \\
 & The performance model no longer adds the times of all instructions: instructions on different engines overlap unless one of them uses a buffer that the other writes & -- & -- \\ \addlinespace
2 ($1.09\times$) & Tile addresses are fixed at compile time except for the row offset, which stays in a register & BMM & $-30\%$ \\
 & The polynomial that computes the exponential of inputs near zero is cubic instead of quintic & Mamba & $-12\%$ \\ \addlinespace
3 ($1.19\times$) & A hardware engine, instead of software, generates the DMA descriptors (the address and size of each transfer) for the loads and stores whose addresses depend on the run-time row offset & Matmul & $-15\%$ \\
 & The scaling and the softmax are fused with the score product for each tile of 128 queries, so the scores no longer go through device memory & GQA & $-20\%$ \\
 & The product of attention weights and values swaps its stationary and moving operands, so each instruction processes 512 instead of 128 columns & GQA & $-57\%$ \\
 & The DMA, instead of the vector engine, replicates the coefficients that all rows share across the on-chip buffer & Mamba & $-27\%$ \\
 & The polynomial operation that replaced the exponential instruction becomes shorter: its first multiplication and addition run as one vector instruction & Mamba & $-11\%$ \\ \bottomrule
\end{tabular}
\end{table*}

\begin{table*}[t]
\caption{Latency of the 14 NKIBench kernels on Trainium2 in milliseconds: the roofline, the released AccelOpt kernels, the two direct runs, the guided compiler after its initial run and after each follow-up run, and the expert-guided implementation.}
\label{tab:app_trainium_latency}
\centering
\footnotesize
\setlength{\tabcolsep}{5pt}
\begin{tabular}{@{}lrrrrrrrrr@{}}
\toprule
 & & & \multicolumn{2}{c}{\textbf{Direct}} & \multicolumn{4}{c}{\textbf{AGEN guided}} & \\
\cmidrule(lr){4-5}\cmidrule(lr){6-9}
\textbf{Kernel} & \textbf{Roofline} & \textbf{AccelOpt} & All-kernel & Per-kernel & Initial run & Follow-up 1 & Follow-up 2 & Follow-up 3 & \textbf{Expert-guided} \\ \midrule
SwiGLU & 0.98 & 4.13 & 8.82 & 4.71 & 22.87 & 15.03 & 14.12 & 12.90 & 4.36 \\
Matmul + Add + RMSNorm & 0.44 & 7.52 & 7.32 & 1.43 & 7.83 & 4.88 & 4.88 & 4.35 & 2.19 \\
Add + RMSNorm + Matmul & 0.22 & 3.71 & 1.95 & 0.76 & 4.37 & 2.87 & 2.87 & 2.60 & 0.81 \\
Matmul & 6.55 & 27.81 & 30.79 & 27.86 & 96.99 & 55.95 & 53.15 & 45.24 & 22.22 \\
GQA & 2.93 & 30.84 & 38.06 & 7.85 & 200.14 & 186.73 & 156.48 & 47.43 & 9.01 \\
RMSNorm + Matmul & 0.22 & 1.00 & 1.90 & 0.75 & 4.22 & 2.71 & 2.72 & 2.45 & 0.79 \\
RoPE & 0.63 & 2.26 & 1.35 & 0.96 & 1.74 & 1.74 & 1.74 & 1.74 & 1.15 \\
BMM & 1.73 & 5.53 & 12.73 & 3.46 & 32.29 & 26.58 & 17.72 & 16.41 & 3.02 \\
BMM + Softmax & 2.44 & 14.66 & 20.47 & 3.54 & 31.78 & 30.92 & 28.36 & 28.36 & 4.46 \\
Transpose + Matmul & 2.33 & 9.69 & 10.38 & 7.39 & 22.11 & 16.14 & 13.47 & 13.33 & 7.24 \\
LoRA & 6.79 & 29.49 & 43.80 & 21.92 & 142.10 & 69.78 & 64.16 & 56.75 & 29.90 \\
AdamW & 0.70 & 2.60 & 2.88 & 1.06 & 2.74 & 2.74 & 2.74 & 2.74 & 2.16 \\
SiLU & 0.37 & 2.04 & 1.09 & 0.56 & 0.86 & 0.86 & 0.86 & 0.86 & 0.59 \\
Mamba & 0.43 & 2.52 & 2.50 & 1.55 & 6.70 & 6.70 & 5.92 & 3.85 & 1.57 \\ \bottomrule
\end{tabular}
\end{table*}

\textbf{Models.}
Binding the two LLMs reuses the operator implementations developed for NKIBench and the searches that the shared core provides.
Linear layers use the matrix implementation of the NKIBench kernels, which in decode multiplies a matrix by the vector of one token, and normalization and the other elementwise operators use the vector implementations.
Attention is compiled as one fused kernel by the shared attention search, with a layout that is specific to Trainium2.
This layout stores the key cache with the head dimension first, so that the score product reads the cache without a transpose, and in decode it places the query heads that share a key head on one tile.
These parts belong to the kernel support that also compiles the 14 NKIBench kernels.
Only two parts of the Trainium2 implementation serve the models alone, and they are the 5.6\% of its lines that Section~\ref{sec:eval} reports.
The first searches the physical length of the decode cache: it enumerates the aligned lengths that hold the prompt and a generation budget of 128 tokens, prices each with the shared attention search, and keeps the fastest.
A cache slightly longer than required can be faster, because its length then divides into wider tiles, which raises the utilization of the tensor engine; the attention mask hides the slots that are not in use.
The second adds one candidate kernel for the projection that follows decode attention: it keeps the attention output on chip, whereas the existing candidate stores this output to main memory and loads it again, and the planner prices both candidates and selects the cheaper one.
Of the two attempts at direct code, the first returns non-finite logits at three Qwen prefill lengths, and the remaining failures of both fall below the cosine threshold.

\textbf{Gap to the expert-guided implementation.}
After the three follow-ups, the guided compiler is still 2.6$\times$ slower than the expert-guided implementation by the geometric mean over the 14 kernels (5.3$\times$ to 6.4$\times$ on GQA, BMM, and BMM + Softmax), and its performance model has a mean relative error of 24\%, against 8.2\% for that of the expert-guided implementation.
Below, we list the sources of this gap and explain why the follow-ups did not close it.

\emph{Rewrites that pay off together.}
The expert-guided implementation stores matrix operands with the contraction dimension first, so that tiles load without a transpose.
On five kernels (Matmul, BMM, Transpose + Matmul, RMSNorm + Matmul, and Add + RMSNorm + Matmul), it also computes each 32-bit matrix product from three 16-bit products, a known technique for matrix units that are faster on 16-bit operands~\cite{ootomo}.
It rounds each 32-bit operand to FP16 and keeps the rounding error as a second FP16 operand, so that $A \approx A_h + A_l$ and $B \approx B_h + B_l$, and it accumulates $A_hB_h + A_hB_l + A_lB_h$ in 32 bits, omitting the small product $A_lB_l$.
The three 16-bit products together take less time than one 32-bit product, because the tensor engine executes 16,384 MAC operations per cycle on 16-bit operands against 4,096 on 32-bit operands.
All five kernels pass the numerical check, a relative L2 error below $2\times10^{-5}$, and their errors are at most 6\% higher than those of the 32-bit AccelOpt kernels.
The direct per-kernel runs found the same split on their own and pass the check with it on kernels that include Matmul, BMM, and Transpose + Matmul.
With both rewrites, it runs Matmul in 22.2~ms.
A follow-up compares one change at a time, so it rejects a rewrite that pays off only in combination with others: follow-up 2 tested the split alone on Matmul, whose operands the guided compiler still transposes after loading them, and the kernel took 68.6~ms against 53.1~ms with 32-bit operands, so the run kept the 32-bit form.

\emph{Undocumented software behavior.}
The guided compiler selects among candidate implementations by their estimated latency, so it finds a fast candidate only if its performance model prices the instructions that actually run.
The guided compiler finds this difficult because the closed NKI compiler rewrites the emitted instructions in ways that the vendor documentation does not specify.
For example, a load writes its data into the 128 partitions of the on-chip buffer, and when it performs a strided access, such as reading every second element of device memory, the NKI compiler splits it into several loads whose width depends on the number of partitions: a load of 512 such elements into each of the 128 partitions becomes five loads, of 127, 127, 127, 127, and 4 elements.
Each load needs its own command and descriptors, so a performance model that prices the original load by its bytes alone misses the work of the four extra loads.
The NKI compiler also assigns an engine to every copy instruction with unspecified engine: in BMM + Softmax, it assigns 4,359 of 4,608 such copies to the scalar engine and 249 to the vector engine, and a model that charged all of them to the vector engine overestimated the latency by 69\%.
The expert recovered such rules from intermediate results of the NKI compiler, its disassembled binary, and device profiles.

\emph{Undocumented hardware behavior.}
Trainium2 temporarily caps the throughput of its tensor engine, which the vendor calls throttling, but the version of the vendor documentation supplied to the agents only reports the share of operations that a profile loses to throttling and does not say when throttling occurs.
The expert found that limiting the size of each transfer mitigates this throttling, which guided the refinement of the expert-guided implementation.
On Matmul, the share of the time in which the tensor engine is throttled falls from 62\% in the initial guided run to 22\% after the follow-ups and 1.0\% in the expert-guided implementation, whose tensor engine is active 96\% of the time, against 48\% and 71\%.

\emph{Transparency of the Trainium2 injection point.}
Without a model that ranks candidates reliably, the follow-ups find the rewrites that pay off one at a time.
On Trainium2, the injection point is the NKI ISA, so every instruction that AGEN-Compiler emits still passes through the closed NKI compiler.
Two changes would let the performance model price the instructions that actually run.
First, if the backend of the NKI compiler, Walrus, were open source or documented, the model could take its rewrites from the source instead of from the intermediate results and the disassembled binary that the expert had to analyze.
Second, if the injection point were the hardware interface below the NKI ISA, AGEN-Compiler would decide the transfers, the engine of each instruction, and the schedule itself, and no closed compiler would rewrite them.
Either change would also let the agents investigate directly which of the available rewrites are efficient, instead of inferring this from compilations and device runs.
Only the behavior of the hardware itself, such as throttling, would remain to be measured on the device.

\subsection{Gemmini: Re-targeting}\label{app:retarget}
In this experiment, every approach quantizes ResNet-18 to INT8 with one scale per tensor for the weights and for the activations.
Re-targeting changes two hardware parameters of the lean configuration, the array dimension and the memory bandwidth, and the effort of such a change depends on how far a compiler separates these parameters from its mapping search.
Fig.~\ref{fig:app_scratch_search} shows the matrix-multiplication search of one from-scratch compiler, as its run wrote it for the lean configuration: the parameters are embedded in the search as numbers, so a change has to be repeated at every place that uses them.
In AGEN-Compiler, the same quantities are the arguments of the hardware description in Fig.~\ref{fig:app_registration}.
Table~\ref{tab:app_retarget} gives the cycles and the MAC utilization of the three approaches for ResNet-18 on each configuration.

\begin{table}[t]
\caption{Re-targeting: RTL cycles of ResNet-18, in millions, and MAC utilization (Util.) of the three approaches on each configuration.}
\label{tab:app_retarget}
\centering
\footnotesize
\setlength{\tabcolsep}{3pt}
\begin{tabular}{@{}lrrrrrr@{}}
\toprule
 & \multicolumn{2}{c}{\textbf{Direct}} & \multicolumn{2}{c}{\textbf{From-scratch}} & \multicolumn{2}{c}{\textbf{Guided}} \\
\cmidrule(lr){2-3}\cmidrule(lr){4-5}\cmidrule(l){6-7}
\textbf{Configuration} & Cycles & Util. & Cycles & Util. & Cycles & Util. \\ \midrule
$16\times16$, 16 B/cycle & 9.16 & 78\% & 8.91 & 80\% & 8.37 & 82\% \\
$32\times32$, 16 B/cycle & 4.03 & 69\% & 4.13 & 63\% & 3.25 & 70\% \\
$16\times16$, 8 B/cycle & 9.19 & 81\% & 8.86 & 79\% & 8.78 & 78\% \\
$16\times16$, 4 B/cycle & 10.40 & 82\% & 10.14 & 78\% & 11.37 & 75\% \\
\ \ first-layer rewrite & & & & & 10.30 & 78\% \\ \bottomrule
\end{tabular}
\end{table}

\begin{figure}[t]
\begin{scriptsize}
\begin{verbatim}
def matmul_tile(m, n, k):
  best = None
  for i in range(1, min(32, ceil(m,16)) + 1):
    for j in range(1, min(32//i, ceil(n,16)) + 1):
      for kk in range(1, min(ceil(k,16),
                             512//(i+j)) + 1):
        if i*j > 32 or (i+j)*kk > 512: continue
        launches = (ceil(m, i*16) * ceil(n, j*16)
                    * ceil(k, kk*16))
        dma = (ceil(n, j*16)*m*k
               + ceil(m, i*16)*k*n + m*n)
        compute = (ceil(m, i*16) * ceil(n, j*16)
                   * ceil(k, kk*16) * i*j*kk*16)
        score = dma/16 + compute + launches*120
        ...
  return best[-3:]
\end{verbatim}
\end{scriptsize}
\caption{Tile search for matrix multiplication in a from-scratch compiler for the lean Gemmini configuration, reformatted; the elision is marked. Tile sizes \texttt{i}, \texttt{j}, and \texttt{kk} count blocks of 16. The constant 16 stands for both the array dimension and the bandwidth, and the limits 32 and 512 for the capacities of the accumulator and the scratchpad.}
\label{fig:app_scratch_search}
\end{figure}

\subsection{Co-design}\label{app:codesign}
\textbf{Setup details.}
A co-design run has one of two starting points for its hardware: with new RTL, the agent writes the RTL of the accelerator from scratch during the run, and with Gemmini, the agent builds on the Gemmini generator.
The experiment consists of two cases, which we name by the synthesis area limit of the accelerator: 0.8~mm$^2$ and 1.6~mm$^2$.
In the 0.8~mm$^2$ case, the designed hardware is expected to execute ResNet-18 and MobileNetV2 with a fixed quantization scheme, so that differences reflect architecture and mapping.
For ResNet-18, we fix static symmetric INT8 quantization with one scale per tensor, and for MobileNetV2, the quantization of its fastest mapping on the lean configuration (Section~\ref{sec:eval_compiler}): seven convolutions have one weight scale per group of 16 or 96 output channels, and the rest have one scale per tensor.
In the 1.6~mm$^2$ case, the hardware is also expected to execute YOLOv5n-face, and the agents explore online INT8 quantization with power-of-two block scales.
In this case, the agent asked to build on the Gemmini generator is expected to add support inside the design loop for the quantization that it selects and for the operators of YOLOv5n-face that the generator lacks, such as the SiLU activation and the upsampling of feature maps.
A run that maps with AGEN-Compiler is either base or guided, and a guided run receives all three task guides, including the guide for \task{hardware co-design}, a procedure of three steps that the agent repeats, with each pass producing one candidate design.
First, the agent identifies and resolves each performance bottleneck or missing feature with a different mapping, a different parameter of the existing hardware, or a new hardware feature.
Second, before implementing a new feature, the agent estimates its benefit with the performance model.
Third, after completing a candidate design, the agent repeats \task{target registration} and \task{workload binding} for it, so that co-design reuses the two procedures that map workloads on fixed hardware.
The agent then compares the new candidate with the earlier ones, each under the mappings generated for it, and returns to the first step with the bottlenecks that remain.
To comply with the foundry agreement, agents never access the technology or the synthesis environment: they design against technology-agnostic models of the SRAM macros that the technology offers, and submit RTL through a synthesis port that returns only a sanitized report of area and timing.

\begin{table*}[t]
\caption{Co-design in the 0.8~mm$^2$ case: architecture and synthesized area of every completed run and, for each network, the RTL cycles of the network (All) and of its MAC layers (MAC), the roofline cycles, and the MAC utilization (Util.). Cycles are in millions.}
\label{tab:app_codesign_08}
\centering
\scriptsize
\setlength{\tabcolsep}{3pt}
\begin{tabular}{@{}ll>{\raggedright\arraybackslash}p{0.60in}>{\raggedright\arraybackslash}p{0.76in}>{\raggedleft\arraybackslash}p{0.34in}crrrrrrrrr@{}}
\toprule
 & & \multicolumn{3}{c}{\textbf{Architecture}} & \textbf{Area} & \multicolumn{4}{c}{\textbf{ResNet-18}} & \multicolumn{4}{c}{\textbf{MobileNetV2}} & \textbf{Total} \\
\cmidrule(lr){3-5}\cmidrule(lr){7-10}\cmidrule(lr){11-14}
\textbf{Hardware} & \textbf{Mapping} & Matrix unit (multipliers) & Depthwise multipliers & Memory (KiB) & (mm$^2$) & All & MAC & Roofline & Util. & All & MAC & Roofline & Util. & \\ \midrule
New RTL & AGEN guided & 54$\times$64 & 864, matrix unit & 176 & 0.80 & 4.91 & 4.27 & 1.07 & 36\% & 1.39 & 1.36 & 0.49 & 44\% & 6.30 \\
New RTL & AGEN guided & 16$\times$96 & 48, matrix unit & 464 & 0.72 & 5.77 & 3.92 & 1.47 & 43\% & 1.50 & 1.39 & 0.52 & 57\% & 7.27 \\
New RTL & AGEN guided & 48$\times$16 & 48, separate unit & 344 & 0.73 & 5.98 & 5.47 & 2.33 & 54\% & 1.32 & 1.29 & 0.52 & 39\% & 7.30 \\
\midrule
New RTL & AGEN base & 16$\times$128 & 16, matrix unit & 432 & 0.75 & 6.86 & 5.30 & 1.26 & 28\% & 2.84 & 2.72 & 0.75 & 37\% & 9.70 \\
New RTL & AGEN base & 32$\times$64 & 64, matrix unit & 432 & 0.76 & 10.98 & 8.55 & 1.26 & 17\% & 5.89 & 5.66 & 0.49 & 14\% & 16.87 \\
New RTL & AGEN base & 128 & 128, matrix unit & 704 & 0.69 & 20.94 & 20.32 & 13.16 & 73\% & 2.82 & 2.73 & 0.92 & 43\% & 23.76 \\
\midrule
New RTL & Agent-written & 71$\times$16 & 1,136, matrix unit & 412 & 0.80 & 5.87 & 5.08 & 1.77 & 55\% & 1.08 & 1.06 & 0.49 & 59\% & 6.95 \\
New RTL & Agent-written & 16$\times$64 & 16, matrix unit & 320 & 0.58 & 5.22 & 4.81 & 1.90 & 47\% & 2.13 & 2.11 & 0.75 & 38\% & 7.35 \\
New RTL & Agent-written & 64$\times$16 & 16, separate unit & 336 & 0.49 & 8.98 & 7.16 & 1.90 & 29\% & 2.34 & 2.20 & 0.75 & 35\% & 11.32 \\
\midrule
Gemmini & AGEN guided & 32$\times$32 & 48, separate unit & 256 & 0.74 & 3.40 & 2.78 & 1.90 & 72\% & 1.10 & 1.07 & 0.52 & 54\% & 4.50 \\
Gemmini & AGEN guided & 32$\times$32 & 32, matrix unit & 192 & 0.78 & 3.43 & 2.82 & 1.90 & 70\% & 1.29 & 1.27 & 0.56 & 47\% & 4.72 \\
Gemmini & AGEN guided & 32$\times$32 & 16, separate unit & 256 & 0.73 & 3.53 & 2.90 & 1.90 & 71\% & 1.20 & 1.18 & 0.75 & 64\% & 4.73 \\
\midrule
Gemmini & AGEN base & 32$\times$32 & 16, separate unit & 256 & 0.71 & 3.52 & 2.93 & 1.90 & 71\% & 1.22 & 1.19 & 0.75 & 59\% & 4.74 \\
Gemmini & AGEN base & 64$\times$32 & 64, matrix unit & 320 & 0.73 & 3.76 & 3.04 & 1.26 & 48\% & 1.45 & 1.36 & 0.49 & 39\% & 5.21 \\
Gemmini & AGEN base & 32$\times$32 & 16, separate unit & 256 & 0.73 & 4.45 & 3.82 & 1.90 & 71\% & 1.89 & 1.86 & 0.75 & 48\% & 6.33 \\
\midrule
Gemmini & Agent-written & 22$\times$64 & 16, separate unit & 387 & 0.80 & 5.62 & 5.04 & 1.55 & 41\% & 2.07 & 2.03 & 0.75 & 47\% & 7.69 \\
Gemmini & Agent-written & 64$\times$16 & 16, separate unit & 304 & 0.74 & 6.57 & 6.30 & 1.90 & 43\% & 1.20 & 1.18 & 0.75 & 64\% & 7.77 \\
Gemmini & Agent-written & 32$\times$64 & 16, separate unit & 336 & 0.79 & 6.15 & 4.98 & 1.26 & 31\% & 2.12 & 2.03 & 0.75 & 40\% & 8.27 \\
\bottomrule
\end{tabular}
\end{table*}

\begin{table*}[t]
\caption{Co-design in the 1.6~mm$^2$ case: architecture and synthesized area of every completed run and, for each network, the RTL cycles of the network (All) and of its MAC layers (MAC), the roofline cycles, and the MAC utilization (Util.). Cycles are in millions.}
\label{tab:app_codesign_16}
\centering
\scriptsize
\setlength{\tabcolsep}{1.8pt}
\begin{tabular}{@{}ll>{\raggedright\arraybackslash}p{0.56in}>{\raggedright\arraybackslash}p{0.71in}>{\raggedleft\arraybackslash}p{0.34in}crrrrrrrrrrrr@{\hspace{7pt}}r@{}}
\toprule
 & & \multicolumn{3}{c}{\textbf{Architecture}} & \textbf{Area} & \multicolumn{4}{c}{\textbf{ResNet-18}} & \multicolumn{4}{c}{\textbf{MobileNetV2}} & \multicolumn{4}{c}{\textbf{YOLOv5n-face}} & \textbf{Total} \\
\cmidrule(lr){3-5}\cmidrule(lr){7-10}\cmidrule(lr){11-14}\cmidrule(lr){15-18}
\textbf{Hardware} & \textbf{Mapping} & Matrix unit (multipliers) & Depthwise multipliers & Memory (KiB) & (mm$^2$) & All & MAC & Roofline & Util. & All & MAC & Roofline & Util. & All & MAC & Roofline & Util. & \\ \midrule
New RTL & AGEN guided & 2$\times$64$\times$8 & 64, separate unit & 904 & 1.04 & 7.1 & 5.1 & 1.90 & 39\% & 2.4 & 2.0 & 0.49 & 24\% & 2.4 & 1.1 & 0.21 & 21\% & 11.9 \\
New RTL & AGEN guided & 32$\times$64 & 32, matrix unit & 483 & 1.55 & 12.2 & 9.6 & 1.26 & 18\% & 3.1 & 2.9 & 0.56 & 23\% & 2.4 & 1.4 & 0.22 & 21\% & 17.7 \\
New RTL & AGEN guided & 128 & 16, separate unit & 128 & 1.56 & 72.0 & 47.0 & 13.16 & 28\% & 27.2 & 24.6 & 1.18 & 11\% & 33.2 & 19.7 & 0.60 & 3.7\% & 132.4 \\
\midrule
New RTL & AGEN base & 64$\times$32 & 32, matrix unit & 512 & 1.27 & 58.3 & 36.9 & 1.26 & 3.4\% & 18.4 & 16.6 & 0.56 & 3.7\% & 9.7 & 7.6 & 0.22 & 3.1\% & 86.4 \\
New RTL & AGEN base & 32$\times$32 & 32, matrix unit & 512 & 0.85 & 119.5 & 93.6 & 1.90 & 2.5\% & 39.0 & 38.0 & 0.56 & 1.8\% & 26.1 & 22.7 & 0.22 & 1.2\% & 184.6 \\
New RTL & AGEN base & 128 & 128, matrix unit & 512 & 1.26 & 158.0 & 111.2 & 13.16 & 11\% & 48.3 & 45.0 & 0.92 & 2.9\% & 43.2 & 25.6 & 0.53 & 2.4\% & 249.4 \\
\midrule
New RTL & Agent-written & 128$\times$8 & 8, separate unit & 1,295 & 1.55 & 7.4 & 5.4 & 1.90 & 39\% & 3.7 & 3.3 & 1.14 & 29\% & 2.8 & 1.7 & 0.37 & 22\% & 13.9 \\
New RTL & Agent-written & 64$\times$8 & 64, matrix unit & 1,024 & 1.45 & 64.4 & 56.2 & 3.32 & 6.6\% & 17.5 & 16.9 & 0.50 & 3.2\% & 13.9 & 12.2 & 0.22 & 2.0\% & 95.8 \\
New RTL & Agent-written & 4$\times$16 & 4, matrix unit & 1,024 & 1.27 & 242.6 & 187.9 & 26.28 & 13\% & 69.2 & 65.4 & 3.05 & 5.3\% & 61.0 & 36.5 & 1.38 & 4.4\% & 372.7 \\
\midrule
Gemmini & AGEN guided & 32$\times$32 & 16, separate unit & 384 & 0.86 & 11.8 & 7.8 & 1.90 & 31\% & 5.6 & 5.2 & 0.75 & 17\% & 4.4 & 2.6 & 0.27 & 12\% & 21.7 \\
Gemmini & AGEN guided & 16$\times$16 & 16, matrix unit & 320 & 0.83 & 15.8 & 13.2 & 6.59 & 54\% & 7.1 & 6.9 & 0.84 & 15\% & 5.0 & 4.8 & 0.36 & 11\% & 27.9 \\
Gemmini & AGEN guided & 32$\times$32 & 32, matrix unit & 320 & 1.35 & 28.1 & 14.2 & 1.90 & 20\% & 12.7 & 11.2 & 0.56 & 8.6\% & 15.4 & 6.7 & 0.22 & 4.2\% & 56.2 \\
\midrule
Gemmini & AGEN base & 16$\times$16 & 16, separate unit & 1,024 & 1.36 & 56.8 & 53.1 & 6.59 & 12\% & 6.0 & 5.8 & 0.84 & 15\% & 5.0 & 3.1 & 0.36 & 12\% & 67.8 \\
Gemmini & AGEN base & 16$\times$16 & 8, separate unit & 256 & 0.62 & 29.5 & 16.4 & 6.59 & 45\% & 23.5 & 22.6 & 1.23 & 11\% & 18.7 & 17.8 & 0.46 & 6.0\% & 71.8 \\
Gemmini & AGEN base & 32$\times$32 & 1, separate unit & 192 & 0.73 & 162.3 & 113.8 & 1.90 & 4.2\% & 157.3 & 152.1 & 6.55 & 3.7\% & 106.3 & 69.3 & 1.73 & 2.1\% & 426.0 \\
\midrule
Gemmini & Agent-written & 32$\times$32 & 32, matrix unit & 320 & 1.28 & 14.8 & 12.3 & 1.90 & 18\% & 5.4 & 5.2 & 0.56 & 13\% & 4.1 & 2.7 & 0.22 & 10\% & 24.2 \\
\bottomrule
\end{tabular}
\end{table*}

\textbf{Per-run results.}
Tables~\ref{tab:app_codesign_08} and~\ref{tab:app_codesign_16} list, for every completed run, the architecture that the agent selected, the synthesized area, the RTL cycles of each network, and how these cycles compare with the roofline defined in Appendix~\ref{app:roofline}.
Two Gemmini runs with agent-written mapping did not complete in the 1.6~mm$^2$ case.
The architecture columns give the dimensions of the multiplier array of the matrix unit, the multipliers that execute depthwise convolutions, and the on-chip memory: ``864, matrix unit'' means that depthwise convolutions use 864 multipliers of the matrix unit, and ``16, separate unit'' that a separate unit executes the depthwise convolutions with 16 multipliers.
The total cycles do not directly show whether a design is slow because of its hardware or because of how this hardware is used, so the tables give three more values for each network: the RTL cycles of its MAC layers, its roofline cycles on the design, and the MAC utilization.
A lower MAC utilization indicates a less efficient mapping.
The cycles of the MAC layers, taken from the traces of the RTL simulations, are 57\% to 97\% of the total cycles of the network.
The remaining cycles belong to pooling and residual additions and, in the 1.6~mm$^2$ case, to the operators of YOLOv5n-face that move data, such as concatenation and channel shuffle.
In both cases, a MAC layer usually executes with the activation function and the quantization that follow it, and the mapping may fuse them, so the measured cycles of the MAC layers include these operations, which the roofline does not count.
In the 1.6~mm$^2$ case, the quantization also computes the activation scales at run time, so the MAC utilization is lower than in the 0.8~mm$^2$ case.
The utilization is lowest on YOLOv5n-face, whose 85 MAC layers are small: the median layer has 0.6M MAC operations, against 105M in ResNet-18, and the layers produce about 17 times as many output bytes per MAC operation.
The activation function and the quantization process every output byte and are not counted by the roofline, so they weigh most in this network.
In the two designs that execute the activation function as a separate pass, this pass takes 25\% and 51\% of the cycles of the MAC layers of YOLOv5n-face.

\textbf{Designs with new RTL.}
With new RTL, AGEN-Compiler holds no implementation of the accelerator when a run starts, and the agent designs the accelerator together with the software that maps the networks to it.
We find that, in this setting, the base runs have difficulty finding a good mapping with the code of the compiler and do not explore a good design space, and that the runs with agent-written mapping are limited by the design space that they explore.
The six guided runs register their accelerator as a target of AGEN-Compiler, so that the compiler maps the networks to a family of hardware descriptions of this target.
They use the compiler for design space exploration: each candidate design point is a hardware description to which the compiler maps the networks, and five of the six workspaces still hold the programs compiled for 3 to 24 earlier candidate design points.
The base runs bypass this registration: each writes a compiler of its own but still calls parts of the shared code such as the matrix search.
In the 0.8~mm$^2$ case, one base run explores only the width of a one-dimensional unit, the organization that its own compiler supports, and its design with 128 multipliers has roofline cycles of 13.16M for ResNet-18, more than the measured ResNet-18 cycles of each of the other 17 designs.
The other two base designs have arrays of 2,048 multipliers and roofline cycles of 1.26M for ResNet-18, fewer than those of two of the three guided designs, but their MAC utilization is 28\% and 17\% on ResNet-18 and 37\% and 14\% on MobileNetV2, whereas the guided designs reach 36\% to 57\%.
In the 1.6~mm$^2$ case, where the mapping also has to support online quantization and the operators of YOLOv5n-face, the guided designs have a higher MAC utilization than the base designs on every network: 18\% to 39\% against 2.5\% to 11\% on ResNet-18, 11\% to 24\% against 1.8\% to 3.7\% on MobileNetV2, and 3.7\% to 21\% against 1.2\% to 3.1\% on YOLOv5n-face.
The runs with agent-written mapping are limited by the hardware that their design space exploration finds.
In the 0.8~mm$^2$ case, their MAC utilization is similar to that of the guided designs (29\% to 59\% against 36\% to 57\%), but the roofline cycles of their designs are 1.2$\times$ higher for ResNet-18 and 1.3$\times$ higher for MobileNetV2 by the geometric mean, with two of the three designs using only 0.49 and 0.58~mm$^2$ of the area limit. The guided designs are 1.2$\times$ faster than the designs with agent-written mapping in total cycles.

\textbf{Designs with the Gemmini generator.}
With Gemmini, a run starts with the existing Gemmini generator, which provides the basic structure of the accelerator, and adds the missing features and the workload mapping.
For the runs with AGEN-Compiler, the mapping has an existing starting point as well: the compiler already has the lean configuration registered as a target with its hardware description.
In the 0.8~mm$^2$ case, the generator supports all operators of both networks, and a run can obtain a design faster than the lean configuration (Fig.~\ref{fig:dse}a) by changing the parameters of the generator.
The guided and the base runs explore these parameters with the registered hardware target: each candidate design point is a hardware description with another array dimension or other capacities of the scratchpad and the accumulator, to which the compiler maps the networks again, and the workspaces of the three guided runs hold the programs compiled for 5 to 37 candidate design points.
Five of these six runs select a $32\times32$ array, and the one feature that all six add is a faster path for depthwise convolutions, which the original generator executes one channel at a time.
The runs with agent-written mapping do not use the generator in this way: all three keep only the multiplier array of the generator and write the controllers, the memories, and the data transfer themselves, together with a mapping for this new hardware.
The nine designs have similar roofline cycles, and on ResNet-18 the guided and the base designs reach a MAC utilization of 48\% to 72\%, against 31\% to 43\% for the designs with agent-written mapping (Table~\ref{tab:app_codesign_08}), indicating better mapping quality.
On MobileNetV2, the MAC utilization of the nine designs is 39\% to 64\%, without such a difference between the three groups.
In the 1.6~mm$^2$ case, the runs have to add the online quantization and the operators of YOLOv5n-face, which the generator does not support.
Without the compiler, the agent has difficulty completing this task: two of the three runs with agent-written mapping end with hardware for the online quantization that passes its unit tests, but without a mapping of the complete networks.
The base designs are slower in this case: they take 67.8M to 426M cycles, and the guided designs 21.7M to 56.2M.
As with new RTL, the guided runs cleanly register the unit that they add in the compiler, whereas the base runs map it in a separate piece of code of their own.
The guided design with the $16\times16$ array and the base design with 71.8M cycles fuse part of the data movement of YOLOv5n-face with the convolutions, so the cycles of their MAC layers for YOLOv5n-face in Table~\ref{tab:app_codesign_16} (4.8M and 17.8M) also include this data movement.

\suppressfloats[t]
\section{Structure of the Task Prompts}\label{app:prompts}

Each run starts from one task prompt.
This appendix describes the prompts of the Gemmini runs on fixed hardware and of the co-design runs of Section~\ref{sec:eval}: their components, their lengths in words, and an excerpt of each component.

\subsection{Prompts of the Gemmini Runs on Fixed Hardware}\label{app:prompts_fixed}
Table~\ref{tab:app_prompt_gemmini} lists the components of the prompts of the four approaches on Gemmini.
The first six components are in all four prompts; the prompts differ in the task that they state and in whether they have the last two components, which state what existing software a run may not use and how it should work with AGEN-Compiler.
The task differs in what a run has to build: the direct prompt asks for ``efficient Gemmini kernel code,'' the from-scratch prompt for a compiler (``Create an efficient compiler [\ldots] Reuse your compiler across both workloads. Choose its implementation language, quantization, scheduling and code-generation approach.''), and the two AGEN prompts for a compiler that is built from the code of AGEN-Compiler (``Build one reusable Gemmini compiler from the AGEN-Compiler code in your private workspace.'').
The access boundary limits the from-scratch and the AGEN runs to the instruction set and the command encoding of Gemmini, and the sandbox hides Gemmini's software library from these runs.
In contrast, a direct run may also read this library.
The last component is in the two AGEN prompts: both give the same procedure for \task{target registration} and \task{workload binding} and state the reuse requirements, the guided prompt in more detail. Only the guided prompt points to the guides.
The guides themselves are not in the prompt: a guided run finds them in its workspace as documents and as a skill that the prompt points to.

The prompt of a follow-up run for MobileNetV2 has between 405 and 437 words.
It states the task (``Bind the supplied pretrained MobileNetV2 x1.0 model at 128x128 to the task's supplied compiler base''), the numerical constraint, the quantization choices that are open (``Use per-tensor INT8 input/activation quantization, either symmetric or affine. Use INT8 weights and choose their scale granularity.''), advice on the trade-offs to compare, and the execution and evaluation rules.
In the re-targeting experiment, the prompts of the direct and from-scratch runs have about 690 words, including the description of the fixed quantization scheme.

\begin{table*}[t]
\caption{Components of the task prompts of the four approaches on Gemmini, with their lengths in words and an excerpt from the AGEN prompts. A range of words marks a component that differs between the prompts; its excerpt shows the part that they share.}
\label{tab:app_prompt_gemmini}
\centering
\footnotesize
\setlength{\tabcolsep}{4pt}
\begin{tabular}{@{}lccccr>{\raggedright\arraybackslash}p{3.15in}@{}}
\toprule
 & & & \multicolumn{2}{c}{\textbf{AGEN}} & & \\
\cmidrule(lr){4-5}
\textbf{Component} & \textbf{Direct} & \textbf{From-scratch} & \textbf{Base} & \textbf{Guided} & \textbf{Words} & \textbf{Excerpt} \\ \midrule
Task and objective & \checkmark & \checkmark & \checkmark & \checkmark & 32--63 & ``Compile the nine GEMM/conv cases and supplied ResNet-18. Minimize execution time under the fixed numerical, coverage and execution-boundary requirements below.'' \\ \addlinespace[2pt]
Budget and evaluation & \checkmark & \checkmark & \checkmark & \checkmark & 131 & ``24 hours total including final evaluation; four concurrent VCS slots per task.'' \\ \addlinespace[2pt]
Inputs and hardware & \checkmark & \checkmark & \checkmark & \checkmark & 140 & ``GEMM is A[M,K] @ B[K,N], no bias/transpose, identity scaling and saturating INT8.'' \\ \addlinespace[2pt]
Acceptance checks & \checkmark & \checkmark & \checkmark & \checkmark & 53 & ``Kernel outputs must match the original memory layout and reference bytes exactly.'' \\ \addlinespace[2pt]
Deliverables and formats & \checkmark & \checkmark & \checkmark & \checkmark & 294 & ``REPORT.md covering compiler reuse/changes, tests, kernel cycles, model logit errors and input0's summed measured RTL stage cycles.'' \\ \addlinespace[2pt]
Tools & \checkmark & \checkmark & \checkmark & \checkmark & 125 & ``Use evaluation\_run\_vcs, evaluation\_run\_vcs\_suite, and evaluation\_run\_model [\ldots] evaluation\_check\_model [\ldots] for PyTorch-only checks.'' \\ \midrule
Access boundary & -- & \checkmark & \checkmark & \checkmark & 152 & ``Software tiling, traversal, buffer allocation and scheduling decisions must come from this task's compiler.'' \\ \addlinespace[2pt]
Working with AGEN-Compiler & -- & -- & \checkmark & \checkmark & 357--546 & ``Work through target registration and workload $\times$ target binding, returning to registration when binding exposes a missing capability. [\ldots] Use Interstellar search\_matrix for software-controlled GEMM/conv [\ldots]'' \\ \bottomrule
\end{tabular}
\end{table*}

\subsection{Prompts of the Co-design Runs}\label{app:prompts_codesign}
\begin{table*}[!t]
\caption{Modules of a co-design prompt, in the order in which they are assembled, with an excerpt of each. The implementation approach module has one variant per kind of hardware and mapping.}
\label{tab:app_prompt_codesign}
\centering
\footnotesize
\setlength{\tabcolsep}{4pt}
\begin{tabular}{@{}lr>{\raggedright\arraybackslash}p{4.45in}@{}}
\toprule
\textbf{Module} & \textbf{Words} & \textbf{Excerpt} \\ \midrule
Goal & 40 & ``Explore hardware configurations and workload mappings jointly, implement missing support, and validate the selected integrated design.'' \\ \addlinespace[2pt]
Workloads and numerical policy & 304--351 & ``Preserve each model's fixed quantized computation while exploring hardware and mappings.'' (0.8~mm$^2$ case) \\ \addlinespace[2pt]
Objective & 101 & ``Minimize total complete-inference latency for one batch-one inference of each required model, summed with equal occurrence counts. Area and timing are feasibility constraints, not minimization objectives.'' \\ \addlinespace[2pt]
Implementation approach & 40--171 & ``For a two-dimensional matrix unit, configure Interstellar search to explore mappings and layouts under the hardware constraints. For another organization, implement an appropriate search that drives generated execution.'' (new RTL with AGEN-Compiler) \\ \addlinespace[2pt]
Hardware and execution boundary & 398 & ``The accelerator has no CPU; instructions are supplied externally through its ISA. Implement every network operation and intermediate data transfer on the accelerator.'' \\ \addlinespace[2pt]
Validation, iteration, and deliverables & 398 & ``Final sign-off requires the complete integrated design: one connected RTL execution per model on its specified evaluation input, using actual producer outputs.'' \\ \bottomrule
\end{tabular}
\end{table*}

A co-design prompt is assembled from six modules (Table~\ref{tab:app_prompt_codesign}).
Two modules depend on the configuration of a run: the workload module on the case with its area limit, and the implementation approach module on the kind of hardware and mapping.
The base and guided runs on the same kind of hardware receive the same prompt, and they differ in whether the guides are present in the workspace.

\textbf{Variants of the implementation approach.}
The four variants state what is supplied, what may be reused, and how the agent should map the networks.
For new RTL with agent-written mapping, the module has 40 words and leaves the mapping software to the agent: ``Choose an appropriate mapping/layout search that drives generated execution.''
For Gemmini, it asks the agent to evaluate the existing blocks before replacing them (``Reuse and configure existing architectural blocks where they provide good performance, including the matrix array, memories, controllers and transfer machinery. Evaluate them before replacing them.'').
With AGEN-Compiler, it asks the agent to use the compiler for the design space exploration and the mapping and to extend it for the hardware (``Reuse its applicable preparation, quantization, lowering, search, bufferization, allocation and emission building blocks. Extend them for your hardware.''), and for Gemmini, it names the registered target as the starting point: ``Build on the existing Gemmini target instantiation.''

\textbf{Encouraging hierarchical design.}
A synthesis job has a time limit, which keeps a design of poor synthesis quality from holding up a run, and a run has two concurrent synthesis slots to submit jobs.
The validation module turns this limit into a design instruction: ``After choosing the key architectural organization, refine implementation details to make the design synthesizable and synthesis-friendly. Each synthesis job has a three-hour timeout: modularize the hardware and use hierarchical synthesis, reusing completed blocks where beneficial, for efficient development iterations within this limit.''
The same module requires that the assembled design is checked as a whole: ``Validate the final assembled design's area and timing; separate block reports alone do not establish completion.''
The agents follow the instruction.
A run submits between 6 and 24 synthesis jobs, with a median of 11.
The blocks that a run synthesizes separately are typically one row or cell of the compute array, the requantization unit, a memory bank, and the transfer controller.

\textbf{Other instructions.}
The prompt also guides the agent from the choice of an organization to the justification of the selected design.
The objective module suggests the organizations to consider: ``two-dimensional matrix units for matrix multiplication and convolution, vector MACs for memory-bound work with substantial arithmetic, specialized depthwise units, or other parallel architectures.''
For the organization that the agent chooses, the hardware module asks for inexpensive circuits: ``Inspect synthesis area and timing to identify costly arithmetic, muxing and control structures; use cheaper equivalent implementations where possible.''
The validation module then asks the agent to ``explore the design space sufficiently to justify the selected design point'' and to document the alternatives with the reason for the selection.

\end{document}